# The balance equation of physics information: Can physics-informed machine learning and experimental observations give you a unique system state?

Li Lin* and Michael Keidar

*School of Engineering and Applied Science,*

*The George Washington University, Washington, DC 20052, USA*

**Corresponding Author: lilin@gwu.edu*

## ABSTRACT

Experimental observations capture only a subset of the variables in physical and engineering systems, leaving others hidden. Therefore, how do we know that the system state is the same when we have the same observations? What if different hidden states can agree with the same observations? The main purpose of this review paper is to raise this question and provide a possible way to answer it. In the past decade, physics-informed machine learning has been developed to predict the experimentally inaccessible parameters. Although each machine learning algorithm will finally choose a system state, there is no guarantee that the chosen one is indeed reality. In this paper, we review this problem, mainly with examples from plasma chemistry coupled with fluid dynamics and pursue a general answer to it. We classify published works by the reason why their observation does not determine a unique state. We then show how machine learning algorithms predict a unique physics system state among multiple possibilities, and why it may not be the truth. Finally, we propose a theoretical approach from information theory, constraint-resolved entropy analysis (CREA), to show that in an experiment or physics-informed machine learning, a physical constraint can exclude possible states and decrease the Shannon entropy of our knowledge of the system, while at zero Shannon entropy, a unique state is determined but with no guarantee that it is true. This theory is proposed here for the first time, and its strict mathematical derivation and proof will follow in future papers.

## I. INTRODUCTION

### A. Hidden variables

An experimental observation of a complex physical or engineering system gives us only a part of the information about the system. There are always parameters that are inaccessible through the observation. For example, a plasma engineering system, such as plasma etching, plasma-enhanced chemical vapor deposition (PECVD) or cold-atmospheric-plasma (CAP) medicine, contains electrons, ions, metastables, radicals and stable molecules, each with its own density as a function of both space and time. It has an electric field, several different temperatures, a gas flow, charges on surfaces, and a fluid that moves, evaporates and reacts.[1,2] The instruments report voltage-current-power information, spectroscopy results, etc., but never the entire set of spatially and temporally resolved chemical species concentrations, temperatures, etc.

Such a system is difficult to know completely, because it couples multiple space and time scales, multiple phases of matter in transport, and multiple kinds of physics. For example, in plasma etching, the relevant times range from picoseconds, for a collision cascade in the solid, to the minutes of the process, and the lengths from the atomic lattice to the size of the reactor.[3] In plasma catalysis, a fast discharge drives slow chemistry on a porous solid.[4] At the wall of a fusion device, individual atomic collisions change the material over years.[5] Gas, plasma, liquids and solid walls exchange particles, charge and energy, such as heat and electromagnetic energy.[6] A typical case is that the electric field heats the electrons, the electrons drive the chemistry and heat the gas, and the gas flow and the surfaces act back on the field. A change in one part therefore reaches the others, while the instruments follow only a few of them.

For a clear discussion, we use four terms throughout this article. First, the “settings” are what the experimenter chooses, such as power, gas flow, voltage and geometry. Second, the “state” is the complete list of quantities that, within the chosen physical description, determines how the system behaves from now on. Third, the “observables,” or the “observation,” are the quantities that the instruments report in the experiment at hand. Finally, the “hidden variables” are the rest: every part of the state that the observation does not contain.

Please note that the hidden variables are not always unknowns, because a physics law can connect a hidden variable to the observation. Also, a variable can be hidden for different reasons. It may be difficult to measure, such as the electric field inside a boundary layer of a few micrometers in thickness. It may be measurable but not measured, such as the humidity of the feed gas on a given day. Alternatively, the observer may suspect that it does not matter. The term has no connection here with the hidden variables of quantum mechanics. This article treats classical physics only.

## B. Uncertainty in our knowledge of the state

If the observation is only a small part of the state, two different states can produce the same observation.[7–9] The observation then cannot distinguish these two states. We call the state non-unique in this case, meaning non-unique for the observer. Of course, in reality, the system itself is always in one unique state. We call it the real or true state, and any other state that an analysis returns in its place a false one. What is missing is our knowledge or understanding of this state. Please note that this article lies within classical physics only; no quantum physics is discussed.

Such missing information differs from measurement error. A better instrument reduces the error of the observed quantity, but the hidden part may still remain undetermined. Figure 1 shows the two situations in which the difference matters. The first one is repetition. An experiment is repeated with the same settings and gives the same observation. However, the system was not necessarily in the same state, since a hidden variable may have changed. All formal scientific studies are required to be repeatable. This issue is thus critical if we cannot even ensure our system is the same when we believe that the experiment is repeated because we have the same observations with the same settings. The second one is reconstruction. An algorithm (especially machine learning prediction) or a simulation (including machine-learning-assisted simulation or modeling) is fitted to the observation and returns a complete state. This state is not necessarily the one that was present, since other states may fit the observation as well. In modeling, we may use criteria such as Occam’s razor[10] to make the result unique. But similar to machine learning algorithms, these criteria are merely a way to choose a state from multiple or even infinitely many choices, with no guarantee that reality is what we chose.

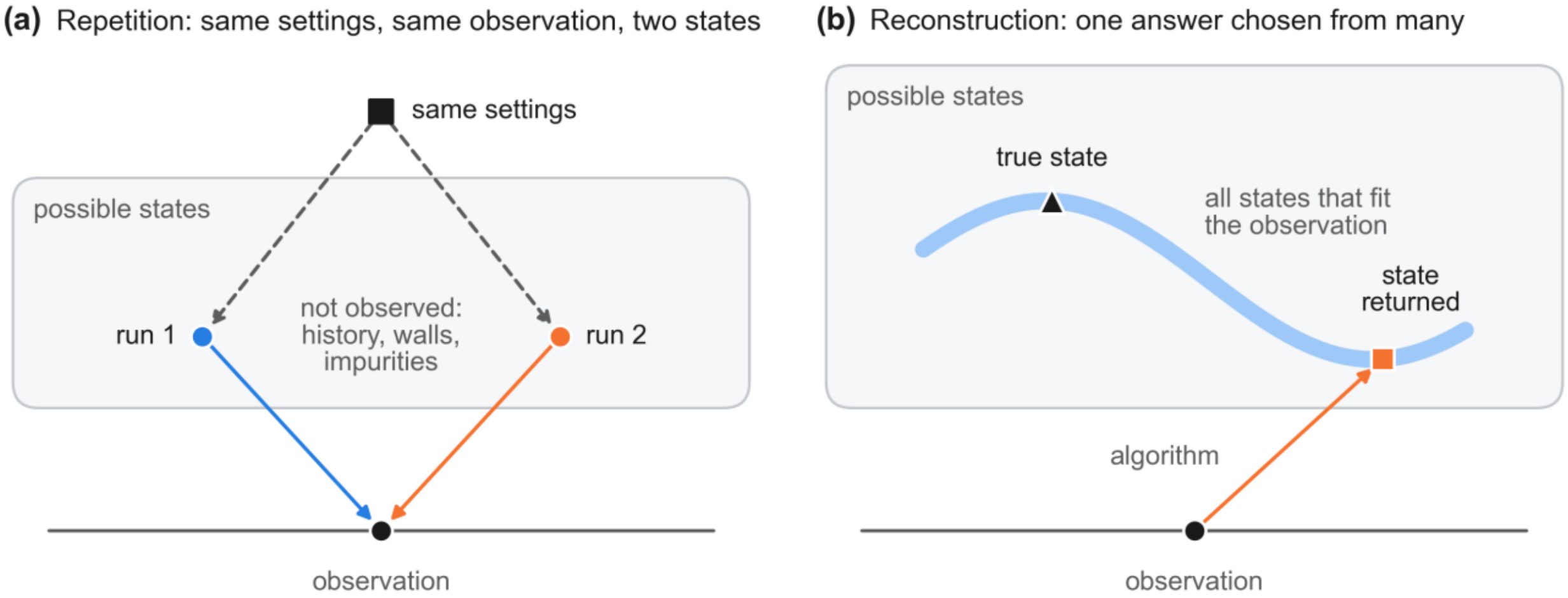

**FIG. 1.** The problem we study in this article. (a) Two runs with the same settings and the same observation in different states. (b) Many states that fit one observation, and the one that an algorithm returns, such as a machine learning prediction or analysis.

The question whether an observation determines a unique state has a long history. It is known as non-uniqueness in inverse problems,[7–9] as identifiability in kinetics,[11,12] and as observability in control theory.[13] In applied physics it is often treated as a technical detail of data analysis. We argue that it deserves more attention, for a new reason. Machine learning now turns sparse observations into complete and convincing pictures of hidden states, and these pictures are easily mistaken for measurements.

## C. The entropy of our knowledge of the state

How uncertain is our knowledge or modeling of a system state? We start this analysis with information theory: Shannon’s entropy quantifies this uncertainty.[14,15] We divide the possible states into cells that are as fine as the question requires. This division is a user’s choice. By dividing the range of a parameter into cells, also known as “meshing the parameter space of the system,” we set the resolution at which this parameter is studied. Finer cells mean more possible states and a larger entropy, but the entropy can also decrease more when constraints are added (discussed in Sec. IV). A number of bits therefore has a meaning only together with the resolution for which it was counted.

Let $P_i$ be the probability that the system is in cell $i$, given everything that we know. The Shannon entropy of our knowledge of the system state is

$$H = -\sum_i P_i \log_2 P_i. \tag{1}$$

If $N$ cells are equally probable, $H = \log_2 N$ bits. This special case is known as the Hartley entropy.[16] In this work, we mesh the probability with equal-size cells to introduce the idea. The equal probability is an assumption to make our demonstration easier to understand. The entropy then measures only how much is still undetermined at the chosen resolution. Two possible states correspond to 1 bit, eight to 3 bits, etc. $H = 0$ means that only one cell is left. The state is then unique at the chosen resolution. Please note that Eq. (1) describes our knowledge about the system and not the system itself. The latter is always in one unique state (we focus on classical physics in this work, not quantum physics). The Shannon entropy that we want to decrease is therefore the entropy of our knowledge or modeling of the system, and the aim is to find the unique and true state. In this article we will also use the term “entropy” as a short form of Shannon entropy, which is also called information entropy,[17,18] and it should not be confused with the thermodynamic entropy.

For example, suppose that a chemical species density may lie anywhere within three orders of magnitude and that a ratio of two between neighboring cells is a good resolution. This makes about ten cells for a density, or 3.3 bits. For a plasma system with 50 chemical species at a location in spacetime, the entropy is thus about 170 bits if the densities are independent of each other and all cells are equally probable.

## D. Numerical simulations cannot determine the real state

A simulation returns every variable at every spatial location and time; in other words, we do have full access to all information in a simulation or modeling of reality. However, these are the variables of a model that is a simplification of reality. Moreover, simulations are not digital twins. A digital twin mimics the structure, context and behavior of a particular system, is updated dynamically with data from this system, can predict its behavior, and informs decisions.[19–22] The exchange in both directions is the key.[19] A simulation that runs once with nominal inputs and is compared with an experiment afterwards has no such link. It describes a typical system, not the one that was present on the day of the experiment, with all its details such as wall-deposited charges (with detailed geometry), coating, impurities, lab environmental temperature and humidity, etc. Such details can change the quantity of interest, and they are often not observed or cannot be modeled. Even an updated model learns only what the data determine. For example, a running simulation can be corrected repeatedly with new measurements, and the gaps between these measurements can thus be filled.[23] In a recent model of an argon-hydrogen arc reactor, called a digital twin by its authors, two parameters, one of them representing the power delivered to the gas, were fitted to two global observations, the chamber pressure and the heat taken up by the cooling coil.[24] On average over 11 runs, the observations were matched to better than 1%.[24] The gas temperature field, with values above 12,000 K, came from the model, because no probe can enter the hot zone.[24] The authors regard the consistency over all runs, in which the fitted power also followed the measured power, as the validation of their model.[24] In our view, however, the fit determines only two global numbers and not the temperature field. Many temperature fields can give the same pressure and the same total heat, and the model returns only the one that follows from its assumptions.

A typical simulation rests on assumptions of three kinds (Table I gives further examples). First, the physics is simplified because the computational resources cannot be infinite, and neither can the human scientists’ programming effort (even with large-language-model-assisted programming). Such a simplification can have consequences that must be taken into account. For example, in arc models that assume local thermodynamic equilibrium, the gas next to the cooled anode is calculated to be cold and almost insulating, so that hardly any current could reach the wall.[25–29] A discharge over water can be another example.[2,6] Its plasma chemistry processes span from the electrons, which respond within nanoseconds, to the species and reactions in the liquid that continue for minutes,[30,31] and the discharge, the surface of the liquid and its conductivity act on each other.[32,33] Even the shape of the dish has an influence.[34] In another scenario, the simulation of ten seconds of treatment took four months of computing time.[35] The result was extrapolated linearly to the 5 min of the experiment, and it was 11 to 73 times lower than the measured values.[35] The authors attribute this difference mainly to the fixed surface of the liquid in their model.[35] Other studies computed the electric field for the first pulse only,[36] prescribed the species that enter the gas jet,[37] assumed a uniform gas and a well-stirred liquid,[31] or kept the shape of the liquid fixed while the plasma was computed.[30] Each choice replaces a part of the hidden state by an assumption. Observations can hardly test these assumptions where they matter most, in the thin layer at the surface of the liquid, because the liquid is usually analyzed only minutes after the treatment,[31] when the short-lived species of this layer have already reacted. In another simulation, the concentration of dissolved OH radicals decreased by up to $10^9$ times within the first 50 µm below the surface.[38] Some of these simplifications became visible when they contradicted observations. However, a dangerous case is that a wrong simplification remains in the result and is not revealed by the observation.

Second, coefficients are fitted or assumed where the physics is not known. In some Hall thruster studies, electrons cross the magnetic field near the exit of the channel much faster than collisions can explain.[39–42] Fluid models therefore may contain an additional, “anomalous” collision frequency, which is adjusted until measured quantities, such as the discharge current, the electric potential or the ion velocity, are reproduced.[43–46] The adjusted profile is not unique: In some regions it can change by an order of magnitude with little effect on the predicted operation,[46] and the resulting changes in the plasma can be too small to detect with the usual diagnostics.[47] For a discharge above water, the loss coefficient of electrons at the surface has commonly been set to one, although no experiment or molecular simulation was known to support this value.[48] When an equivalent coefficient is varied, the computed electron density near the surface can increase by three orders of magnitude or more.[48] The common feature of these examples is that a coefficient is neither measured in situ nor verified by other means of observation, so that a part of the hidden state follows from the choice of this coefficient.

Figure 2 shows how such coefficients are fitted. The three examples are ordered from good to poor support by data. The rate coefficient for the ionization of argon is the best case, as shown in Fig. 2(a). The cross section has been measured with an uncertainty of about 5%.[49] To obtain a rate coefficient, it is averaged over an assumed energy distribution of the electrons, usually a Maxwellian distribution, and the result is approximated by a set of formulas published elsewhere.[50–52] The second example is the probability that an oxygen atom is lost when it hits a steel wall, as shown in Fig. 2(b). The published values scatter by more than two orders of magnitude.[53] The condition of the surface, the ions and the light that reach the wall, and the method of measurement can all contribute to this.[53] Models of oxygen plasmas need one value of this probability, and some of these models take it from one fitted curve.[54,55] Up to 13 Pa, the curve differs from several of the measured values by about two times and from one by about ten times. At higher pressures, the difference is often larger. The third example is the anomalous collision frequency, as shown in Fig. 2(c). It is adjusted until the simulation agrees with the observation. In one study, two profiles gave nearly the same ion velocity and nearly the same discharge current (4.21 A and 4.08 A, measured 4.24 A), although they differ by about ten times at one position.[56] The observation cannot distinguish between these two profiles.[56] In another thruster, the coefficient had first been fitted to the measured ion velocity.[57] When it was later derived from laser measurements, the fitted and the derived profile roughly agreed farther downstream, but the deep minimum of the fitted one was not found.[57] The order of the three examples follows from how each coefficient was obtained. The cross section was measured independently of any plasma model. The loss probability was measured under conditions that can differ from those of the model. The collision frequency was adjusted to the same observation that the simulation has to explain. The agreement of the simulation with this observation is therefore no evidence for the fitted collision frequency, because the adjustment has produced the agreement.

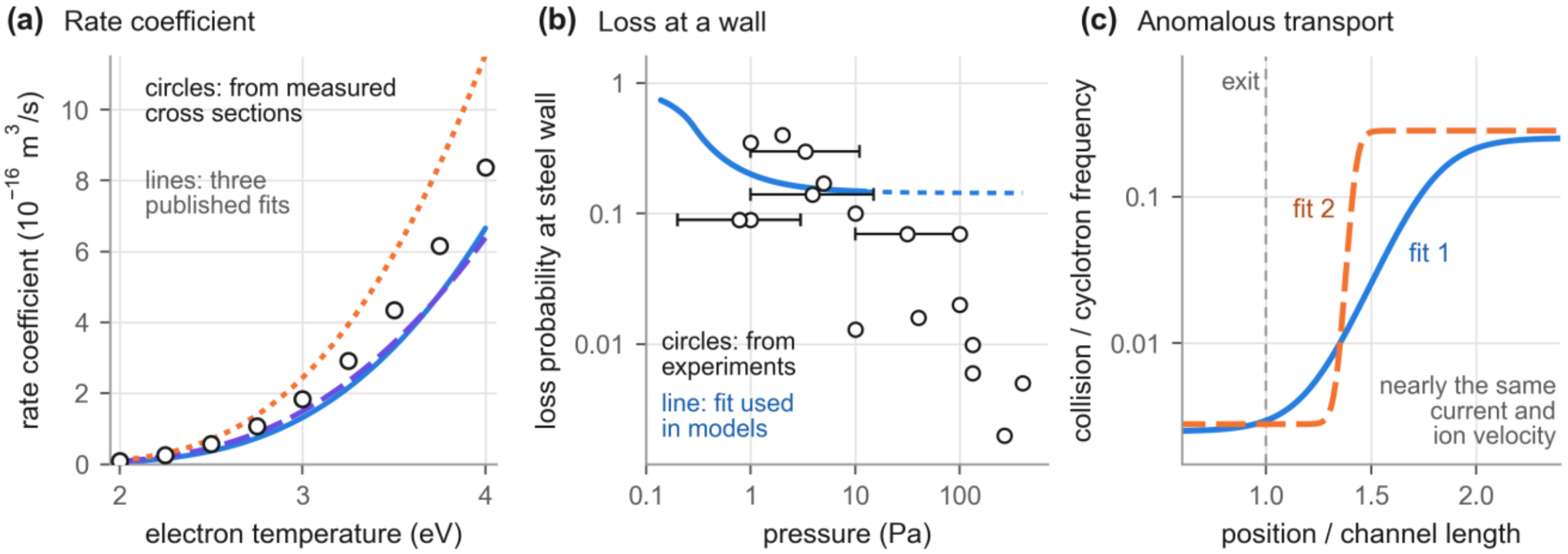

**FIG. 2.** How the coefficients of a simulation are fitted. (a) Rate coefficient for the ionization of argon by electrons. Circles: calculated from measured cross sections[49] for a Maxwellian distribution. Lines: three formulas used in published models.[50–52] (b) Probability that an oxygen atom is lost when it hits a stainless-steel wall. Circles: selected values derived from experiments, as listed in a review.[53] Horizontal bars: ranges of pressure for which one value is listed. Blue line: fit used in plasma models,[54,55] dashed above 13 Pa, the highest pressure of the first of these models. (c) Anomalous collision frequency in a Hall thruster, divided by the cyclotron frequency, for two fits to the same observation, drawn from the published parameters.[56,58]

**TABLE I.** Further examples of what a simulation adds to the physics laws.

| Kind of addition | Examples | Reason | Consequence for the hidden state |
| --- | --- | --- | --- |
| Simplified physics | Ionization rate set by the local electric field in streamer models[59] | Electron energy is not followed | Artificial growth of plasma at steep gradients |
| | Two instead of three dimensions for an instability in Hall thrusters[60] | Computing time | Computed electron transport is higher in two dimensions than in three |
| Fitted or assumed coefficients | Rate coefficients of plasma chemistry[61] | Often no direct measurement | Most species densities in one helium-oxygen model are uncertain by 2 to 5 times |
| | Constants of turbulence models[62] | Averaging leaves unknown terms | The best constants change from one data set to the next |
| | Evaporation coefficients[63] | Processes at the interface are not resolved | Reported values span three orders of magnitude |
| Mathematical devices | Compression of the gas-liquid interface[64] | Interface would become diffuse | Strength is chosen by the user and changes the error of the computed curvature |
| | Few heavy macroparticles instead of all electrons[65,66] | Computing time | Noise acts like additional collisions and changes the energy distribution |

Third, some changes serve only the computation and have no physical meaning at all. An artificial viscosity was added to the equations of gas dynamics so that shocks could be computed.[67] An incompressible fluid was given an artificial compressibility.[68] In particle simulations of plasmas, constants of nature are often changed to reduce the computing time.[69] In a simulation of a Hall thruster, the permittivity of vacuum was multiplied by 2500 and the ions were made 1000 times lighter.[69] The computed global performance still agreed with the measurements to within 15%.[69] The simulation then deliberately solves equations that differ from those of the real system. The agreement within 15% concerns only the global performance. It does not show how the changed constants affected the hidden variables. The effect of an artificial viscosity vanishes when the grid is refined,[67] provided that this viscosity is scaled with the size of the grid cells, and careful authors test how a scaled constant changes the result. A fitted transport coefficient offers no such limit.

As a result, a simulation can agree with the observables although its hidden variables can be wrong, because errors can (partially) cancel. A zero difference between computation and measurement does not show that the individual errors are zero, and adjusting parameters until the result agrees is a calibration and not a validation.[70] A well-documented case comes from low-pressure argon discharges: Early particle simulations reproduced the measured electron energy distribution without collisions between electrons.[65,71] A later study showed that these collisions do matter: Numerical noise had by chance replaced them at nearly the correct rate, and the study called the earlier agreement “essentially fortuitous.”[65] In simulations of an argon discharge, the plasma density changed by more than two times with the number of computational particles, while the energy distributions of the particles that reach the electrodes stayed almost the same.[72] In the first of these two cases, a wrong cause, the numerical noise, gave the correct distribution. In the second, the distributions at the electrodes cannot distinguish the correct density from the others. Agreement with an observation thus proves neither the causes in the model nor the quantities on which this observation hardly depends. However, simulation still remains indispensable. It shows which states are possible, excludes those that violate the physics laws, and explains certain trends. If a problem is specified completely, including the numerical parameters, independent codes of the same type can agree with each other.[73] But a real experiment is never specified completely. A simulation therefore shows which state follows from the assumptions, not which state was present.

## E. Scope and contribution

Overall, this work lies within classical physics and has no quantum physics involved. The main purpose of this article is to raise the question in its title. The theory that we propose in Sec. IV follows from this question as a way to address it. Section II asks why the observation of an experiment does not determine a unique state. In that section, we summarize and analyze the published experimental studies, mainly on low-temperature plasmas, but also show that the same issues occur in fluid dynamics and solid-state materials science. Section III focuses on machine learning predictions, including why they usually return a unique state, how algorithms select a state, and why a unique state can differ from the real one. Section IV is our perspective: An information theory approach, which we call constraint-resolved entropy analysis (CREA), to give an insight into solving this problem. It counts the information that physics laws, observations and assumptions contribute to our knowledge of the state, and the missing information that the algorithm replaces by its own choice. We test this theory on an example of a moving body and on a model of an argon discharge, which we analyze with a count of the possible states and with a physics-informed neural network (PINN), and compare it with existing theories. Section V concludes the article and proposes a new field of research as future work, the completeness of experiments and of physics-informed machine learning.

# II. WHY OBSERVATIONS DO NOT DETERMINE A UNIQUE STATE

Experiments are our only direct contact with any physical system in reality. In this review paper, we summarize five reasons why an observation cannot give us a unique system state, as shown in Fig. 3.

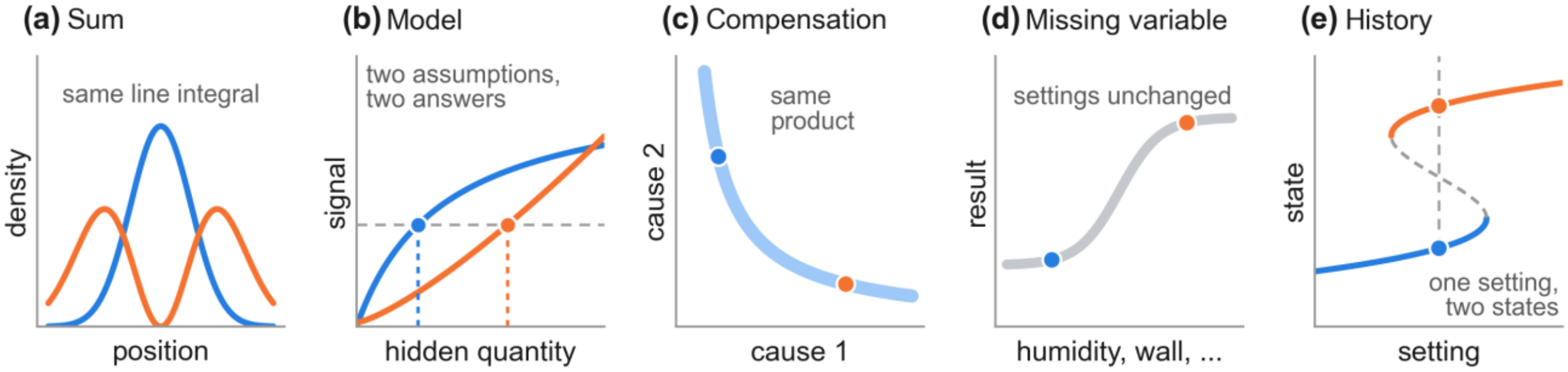

**FIG. 3.** Five reasons why an observation does not uniquely determine the state. Blue and orange mark two different states. (a) Two distributions have the same integral along the line of sight, while the experiment only observes the integration result, leaving the two distributions indistinguishable. (b) One signal corresponds to two values of the hidden quantity under two different assumptions. (c) Two pairs of causes give the same product. (d) A variable that is not (or cannot be) observed changes the result although the settings are the same. (e) Two stable states exist for the same setting, and the history determines which one is present (the memory effect of a system). The dashed part of the curve is unstable.

## A. One signal is the sum of many contributions

The first reason is straightforward: Many experimental instruments integrate the input. For example, a spectrometer collects radiation along a line of sight, a microwave signal averages over the plasma, and a chemical analysis averages over the sample. This means that the local values are then hidden inside the sum.

In plasma experiments, the electric field in a discharge can be measured with a laser whose second harmonic appears where a field is present (electric-field-induced second harmonic generation, E-FISH).[74,75] With the usual focused beam, the signal depends on the whole field profile along the beam and not only on the field in the focus, and this profile is usually not known in advance.[74] A recent comparison of reconstruction methods shows the consequence.[76] A linear inversion could reproduce the signal well with a field that differed from the true one, and the result depended on the initial guess.[76] With a method that assumes axial symmetry, nearly the same field was obtained for every initial guess.[76] Simulations of streamers (thin, fast-growing discharge channels) with known fields were used to test the common optical method for the peak field.[77] The true peak could be about 1.5 times the value that this method gave, because the detected emission comes from a region in which the field varies strongly.[77] For a pulsed nitrogen jet, microwaves gave the decay of the electron density, but its absolute value only to within an order of magnitude, because the volume of the plasma had to be estimated.[78] Such a signal does not determine how the field or the density is distributed in space, because many distributions have the same sum. The missing information had to be supplied separately, for example by an initial guess, an assumed symmetry or an estimated volume, and the local value is only as accurate as this additional information.

A probe or sensor in a fluid often responds to several reactive species. For one reference plasma jet, two established methods gave very different densities of dissolved OH, probably because atomic oxygen turns the probe of one method into the same product as OH.[79] The usual markers for OH, singlet oxygen and ozone have similar problems.[80] The indigo test for dissolved ozone also responds to the chemistry of peroxynitrite, and an independent test indicated that the discharge under study produced no dissolved ozone at all.[81] Here the sum runs over species instead of positions. The result is attributed to one species, and the signal does not show whether other species have contributed. For the dissolved OH and for the indigo test, a second method, which responds to the species in another way, gave a different result.[79,81]

## B. The observation becomes a quantity only through a model

Most of the quantities that interest us are not measured directly.[82] For example, a plasma generator delivers a current, a voltage or a number of photons in optical diagnostics, while a model of the measurement turns this signal into an experimentally inaccessible particle density or a temperature. Such a model always contains assumptions, for example about the energy distribution of the electrons, the geometry or the calibration, while sometimes there are multiple reasonable models for the same data.[83] A hidden quantity that is computed in this way is thus a result of the observation combined with modeling assumptions. If an assumption is wrong or inaccurate, the result is shifted, regardless of the quality of the instrument.[82] In addition, if a parameter is fitted with a problematic model, it can absorb a part of the error of the model and appear more certain than it is.[84] If the assumptions change, we might see that the same observation gives another estimate of the state.

The electron density and temperature of a plasma are often derived from the ratios of emission lines, with a model of the excited states.[85,86] For argon, a recent analysis found no unique solution but continuous bands of density and temperature that fit the same line intensities almost equally well.[87] The position of the bands depended on the chosen lines and on the assumed energy distribution of the electrons.[87] The authors propose an additional optimization strategy to obtain a unique solution.[87] In an atmospheric argon plasma, the density derived from one line spectrum decreased by about an order of magnitude when the assumed energy distribution was replaced by one obtained from the continuum spectrum.[88] Even laser scattering, which is regarded as one of the most direct methods, needs such an assumption.[89] For one discharge the best estimate of the electron temperature could be 2.38 eV or 1.98 eV, depending on which of two distributions was assumed (Maxwellian, or Druyvesteyn with fewer fast electrons at the same mean energy).[89] These values belong to the higher of two voltages, where the data clearly favored the Maxwellian.[89] At the lower voltage, where the signal was weaker compared with the noise, the data could not distinguish them.[89] For the electrostatic probe, one study compared the densities that several theories derive from the ion current with the density that follows from the measured electron energy distribution.[90] In an argon discharge example, one theory gave 2.5 times this reference value and another only about one sixth of it.[90] The term “temperature” can even refer to several quantities. In a gliding arc, laser scattering gave 1100 K for the translational motion of the gas, while the spectrum of OH gave 4300 K for its rotation.[91] In another discharge a single OH spectrum gave 848 K when it was fitted with one temperature, although this fit was poor, and 343 K and 7800 K when it was fitted with two.[92] The signals themselves are not in doubt in these examples. They depend on details that the model has to assume before it can return a number, such as the energy distribution of the electrons, the motion of the ions near the probe or the rotation of the OH molecules. Where several states or several assumptions reproduce the signal equally well, as for the argon lines, the signal cannot correct a wrong choice.

Densities of atomic oxygen are commonly obtained by laser-induced fluorescence that is calibrated with xenon.[93,94] In 2021 a direct measurement gave a xenon cross section of less than half the accepted value, so that published densities might have to be reduced.[93] A later experiment with fully dissociated oxygen supported the older ratio of the cross sections.[94] The fluorescence signal itself cannot distinguish the correct value from the incorrect one. In another case, a group corrected its published densities of atomic oxygen upward to 2.9 times the original values, nine years after the original paper, because of the way in which the mass spectrometer had been calibrated.[95] For electrons that a plasma injects into water, a corrected conversion of the optical signal changed the estimated depth of the layer from 2.5 nm to 12.3 nm.[96,97] Only the factor that converts the signal into a density or a depth was changed or questioned here. Such a factor acts on all data of a method in the same way. Repeated measurements can thus agree with each other and, more dangerously, give no indication of the error. The error is detected only when another method is used or when the factor itself is checked.

The optical emission of excited OH and CH (chemiluminescence) is widely used as a measure of the heat release in flames.[98,99] Detailed studies found that these emitters do not reliably show where a flame is locally extinguished,[98] and that they do not show where the heat is released when the mixture varies in space.[99] In turbulent flows, the rate at which the motion turns into heat is often estimated from one velocity component, with the assumption that the small eddies are the same in all directions.[100] In the wake of a cylinder at a low Reynolds number, nine of the twelve terms of this rate were measured.[100] The result was about 1.45 times the usual estimate in the middle of the wake and about 1.8 times this estimate near its edge.[100] In semiconductors, the number of charge carriers is usually derived from the Hall effect with a formula for one kind of charge carrier.[101] For a thin layer of gallium nitride, this formula gave only about half as many charge carriers at 2 K as at room temperature.[101] The authors attribute this apparent decrease to the formula, because two kinds of charge carriers were present.[101] Below 20 K, however, their own model with two kinds of charge carriers did not describe all measured curves with the same parameter values either.[101] In each case, the usual evaluation is valid only for a simple situation, such as a uniform mixture, turbulence that is the same in all directions, or one kind of charge carrier. The signal alone does not show whether this situation is present. The problem was found only because more information was available than the evaluation requires, for example nine of the twelve terms in the wake.

These examples are of two kinds, which have to be distinguished. A wrong calibration constant is an error. It can be corrected, and the state is then as well determined as the correction allows. An assumed energy distribution is different, because the observation itself can allow several distributions. Only the second kind is non-uniqueness in the strict sense. For the user of a published number, however, both have the same effect: the number contains an assumption that is neither visible nor transparent.

## C. Different causes compensate each other

A global output such as a yield, a rate or an efficiency is the result of several processes. A change in one can be balanced by a change in another.

In the 1980s, energy efficiencies of up to 90% were reported for the splitting of $CO_2$ in microwave plasmas.[102] They were explained by molecules that vibrate strongly while the gas stays cold.[102] When the gas temperature was later measured inside a comparable reactor, the core was found to be as hot as 3000 K, and the conversion in this reactor could be explained satisfactorily by heat alone.[102] Attempts to reproduce the 90% were not successful.[102] The conversion is not necessarily controlled by just these two mechanisms, because direct electron impact could also contribute to the dissociation.[102] The measured conversion alone had not distinguished these mechanisms. In plasma catalysis, a packing changes the electric field, the residence time and the surface simultaneously.[103] Compared with the empty reactor, the best beads gave about twice the conversion at equal gas flow and about four times the conversion at equal residence time.[103] The part of the ammonia yield that belongs to the catalyst can be obtained by subtracting a run without catalyst.[104] This assumes that the two contributions simply add up.[104] The authors of one such study use this as an approximation at low conversion and note that the two are probably coupled.[104] In another study, the yield at 190 °C was practically the same with and without ruthenium on the packing.[105] The authors suggest that the metal made the small discharges in the packing more intense, so that they also decomposed more ammonia.[105] They do not rule out that the metal also helped the synthesis at its surface, but they consider this effect negligible.[105] Several causes change together in these studies, while the output is a single number, and one number alone cannot distinguish the contributions of several causes. Measuring or fixing one of these causes, such as the residence time, removes the ambiguity for this cause only. In the packed reactor, the electric field and the surface still change together.

In a neon discharge, the emission spectrum could not distinguish which of two excitation processes had been overestimated.[106] Only the sum of the two corrections was determined, and an additional assumption was needed to distinguish them.[106] Combustion chemistry has studied this problem most thoroughly. A mechanism for propane was fitted to 21 measured targets with 38 adjustable parameters, and two different choices of the free parameters reached nearly the same quality.[107] A later study with many flame speeds improved the predictions of its model, but states that it is “impossible to constrain the model parameters to a unique set.”[108] The simplest case is a chemical reaction chain of first-order steps such as A → B → C → ..., while a realistic chemical system contains a complex chemical reaction network. If only the final product or certain species in the middle can be observed, the rate coefficients of any two steps before the observed species can be exchanged without any change in the observation. An ambiguity of this kind has long been known in chemical kinetics.[109] It also occurs when the optical absorbance of the mixture is measured and the absorption strength of B is not known.[109] The reaction law itself can remain undetermined as well, because a wrong law can be balanced by a wrong activation energy. In a test with simulated data, the progress of a reaction in a sample heated at one constant rate was calculated.[110] Nine different reaction laws could fit this curve, with activation energies between 51 and 290 kJ/mol.[110] The data for four heating rates together were consistent only with the correct law.[110] These ambiguities do not come from measurement errors. The observed quantity contains the coefficients only in certain combinations, such as a sum, and a combination can stay the same while each coefficient changes. More data of the same kind therefore help little to distinguish the individual coefficients. Data under other conditions can help, because the combination then changes, as the four heating rates show.

In dense suspensions, both the forces in the liquid between the grains and the friction at their contacts can raise the viscosity.[111] The viscosity did not show where the friction became dominant, but the difference between two normal stresses did, because its sign changed.[111] Long polymer molecules reduce the friction of a turbulent flow of water in a pipe. In one experiment at a fixed Reynolds number, the average friction was almost the same with 20 ppm and with 60 ppm of polymer, but the flow was different.[112] In the first case, short bursts of turbulence were separated by calmer regions.[112] In the second, the whole flow fluctuated weakly because of an instability that the polymer itself causes.[112] In solid-state materials science, narrow copper lines have a higher resistivity than thick copper, because electrons are scattered at the surfaces and at the boundaries between the grains.[113] In earlier work, measured values were fitted equally well with no effect of the surface and strong scattering at the grain boundaries, or with the strongest possible effect of the surface and weaker scattering at the grain boundaries, as long as the grain size was only assumed.[113] In photocatalysis with metal nanoparticles, the same rates have been explained either mainly by energetic electrons[114] or by simple heating.[115] The dispute continues, because the two sides do not agree on the temperature at the reacting sites.[115] In all four examples, two causes act on the same quantity, and the same value can come from different contributions of the two causes: the forces in the liquid and the friction, the bursts of turbulence and the instability, the surfaces and the grain boundaries, or the electrons and the heat. The measured value does not distinguish these contributions. A second quantity can distinguish them, such as the sign of a stress difference, the pattern of the flow or a measured grain size. If this quantity is missing or disputed, the question remains unresolved, as for the photocatalysis.

## D. Variables that matter but are not observed

In reality, no list of experimental or engineering application hardware settings is complete. An experiment can involve hundreds or even thousands of choices, and many of them are taken for granted.[116] Some variables are not even noticed but can significantly affect the system dynamics. Some are known but not measured or not reported, such as the condition of a reactor wall. Others are measured but cannot be controlled, such as the humidity of the hardware environment. In all three cases, two runs with the same listed settings can be in different states. In the first two cases, the observation gives no indication of the reason. Plasmas are affected in particular, because they can react strongly to small changes.[117] When the first copies of a reference cell were compared, even current and voltage differed unexpectedly.[117] The reasons were found in cables, matching networks and small changes to the cell.[117]

In plasma science, the impurities in the gas supply are a typical case, especially when the plasma chemistry target species are at ppm-level concentrations while the purity of the gas in the cylinder is at a level of about 99.9999%. The impurity level is thus comparable with the target chemical species concentrations. For example, the humidity of the feed gas changes the reactive species of an atmospheric plasma jet strongly, which is well known.[118,119] In another published work, the density of atomic oxygen measured in dry gas could not be reproduced after water had once passed through the gas line, and the authors attribute this to water that remained in the line.[120] In both examples, a small amount of water changes the chemistry. In the second, it probably came from an earlier use of the gas line and not from the gas, so that even a complete list of the settings would not have contained it.

The walls are another typical case. In nominally the same chlorine plasma during silicon etching, silicon chlorides made up 18% of the gas with one wall coating and 62% with another.[121] The probability that an oxygen atom is lost at a steel wall scatters widely in the literature [Fig. 2(b)], and very few studies report the history of the sample.[53] The loss of chlorine atoms on a reactor wall changed when 5% oxygen was added to the gas, and again after an hour of oxygen plasma.[122] The wall thus takes part in the chemistry. It influences which species return to the gas, and its condition depends on the previous operation of the reactor. The state of the gas therefore depends on a surface that is usually neither a setting nor part of a measurement in the gas.

The treated object, the electrical circuit and the test facility also belong to the system. The electrical character of the treated object acts back on the discharge. Common laboratory targets give a plasma that differs significantly from the one in contact with a human body, and the electrical properties of the target are often not mentioned in publications.[123] In an argon jet over water that was driven by short voltage pulses, brief breakdowns changed into a discharge that lasted for the whole pulse when the resistance between the water and the ground was lowered.[124] For the reference cell mentioned above, a comparison of six copies in five laboratories showed that the external circuit influences the discharge significantly.[125] For Hall thrusters the vacuum chamber is part of the system. Its metal wall supplied electrons that neutralize the ion beam, which does not happen in space,[126] and the thrust of a 20 kW thruster was 6% to 8% higher at the higher of two background pressures.[127] For thrusters with a power above several hundred kilowatts, the propellant flow exceeds the pumping speed of most laboratories.[128] A quasi-steady test, in which the propellant flow is pulsed and the thruster is characterized before the chamber reaches a critical pressure, has therefore been studied with simulations.[128] Charge can remain from an earlier discharge. The charge that one ionization wave leaves on a surface can influence the next one.[129] Dust grains can keep a positive charge after the plasma has been switched off, and its amount depends on the electric field just after the switch-off.[130] Even the instrument can change the system. The laser used for scattering measurements can heat the electrons.[131] In argon plasmas near atmospheric pressure, the measured temperature rose by up to 20% at a high laser fluence, and the authors warn that a commonly accepted fluence already disturbs cold plasmas.[131] The same problem occurs in solid-state materials science. A hidden variable of this kind can be found if many runs are logged. In 8470 robotic syntheses of perovskite crystals, differences between batches pointed to traces of water, and controlled experiments confirmed this.[132] A good design can also keep the number of hidden variables small from the beginning. In one study, water droplets of known size crossed a uniform discharge.[133] The plasma, the droplets and their paths were all measured, and a model then predicted the chemical conversion without any fitting parameter.[133] Four copies of a reference plasma jet agreed within 15% in power and about 3% in ozone density when they were operated with the same equipment.[134] Most of these examples raise the question where the boundary of the system is drawn. It is usually drawn around the plasma. The target, the circuit, the chamber wall, the charge on a surface or the instrument then do not appear in the description, although they act on the plasma. The last two studies drew this boundary wider, because they measured such parts or kept them the same.

## E. The memory effect

The memory effect of a physical system is another important issue. In Sec. I A, the state was defined as the complete list of quantities that determines how the system behaves from now on. Such a system is known as a Markov system. The past acts only through the traces that it has left in the present state, for example a charge on a wall, a coating or a warm electrode, and these traces are themselves variables of the state. In this sense, a complete state needs no memory. On the microscopic level, a classical system is a Markov system if it is closed or its driving is given, because the present positions and velocities of all particles, together with the fields, determine its further evolution. Researchers, however, usually follow only a few macroscopic quantities, such as a density or a current. The memory effect appears in the model or in the understanding of the system, because the list of variables is incomplete (usually impossible to be completed in a complex engineering scenario) or the hidden ones are not predicted correctly from the observation.[135–138] Memory is therefore not a property of the system alone.[139] It depends on the variables with which we describe the system.[139] The simplest case has one observed variable $y$, for example the current to a wall, and one hidden variable $z$, the charge on this wall, which leaks away with the time constant $\tau$. The equations are $\mathrm{d}y/\mathrm{d}t = f(y, z)$ and $\mathrm{d}z/\mathrm{d}t = y - z/\tau$. Together they have no memory. If only $y$ is observed, $z$ has to be replaced by the solution of the second equation, $z(t) = z(0)\, e^{-t/\tau} + \int_0^t e^{-(t-s)/\tau}\, y(s)\, \mathrm{d}s$. The first equation then contains the past of $y$ and the unknown initial value $z(0)$. These two terms only replace the hidden charge, and no physics has been added. Such a replacement is exact for any number of hidden variables, if the complete system has no memory, and it is known as the Mori–Zwanzig formalism.[135–138] If we do not know that a hidden variable exists, our model contains neither of the two terms, and the real system then seems to have a memory. Not every missing variable has this effect. The variable must have been changed by earlier events, keep this change for some time or permanently, and act back on the observed variables. An impurity that stays constant, for example, changes the result (Sec. II D) but causes no memory effect. In some cases, the missing variable was identified, and the memory disappeared, at least for the most part. In a microwave plasma, two states appeared at the same pressure, power and gas mixture, but this hysteresis, a dependence on the past, disappeared when the results were plotted against the density of the neutral gas.[140] In simulations of two fluids in a porous medium, the capillary pressure was not a unique function of saturation.[141] It became nearly unique when the area of the interfaces and the connectivity of one of the fluids were included.[141] The system itself stayed the same in these cases, and only the list of variables was changed.

The importance of a memory effect also depends on the time scales. If the hidden variables relax much faster than the observed ones change, the memory is short and can often be neglected.[142] If the time scales are similar, it cannot.[142] In simulations of nanosecond discharges, for example, the production of excited species that was calculated from the present electric field alone had errors of up to several tens of percent, because the electrons need time to adjust their energy.[143] A much longer case is a barrier discharge between insulators. After it had been operated, a lower voltage was sufficient to ignite it again, because charge had remained on the insulators, and about 14 hours passed until the original conditions had returned.[144,145] In both cases, the observed quantity already has its present value, while the hidden one, the energy of the electrons or the charge on the insulators, still has a value from an earlier time. The same observation can therefore correspond to different hidden states, for nanoseconds in the first case and for hours in the second. An observer who measures only the gas and the voltage finds that the discharge depends on its operation on the day before. If this charge is the only trace of the past, a description that also contains this charge needs no memory. This relation between the past and the hidden variables can even be used in the opposite direction. Under certain conditions, a sufficiently long history of one observed quantity can replace the hidden ones.[146,147]

Two situations have to be distinguished in the examples that follow. In the first, a hidden variable relaxes slowly, and the system has not yet reached a steady state. In the second, several stable states exist for the same settings, and the past has determined which of them is present as shown in Fig. 3(e). In both, the present settings alone do not determine the state.

In plasma science, both are usually known to researchers. The slow loss of the surface charge described above belongs to the first situation. The other examples in this paragraph belong to the second. A chlorine discharge could have two states at the same settings.[148] In a microwave reactor, two states existed at identical power, pressure, flow, magnetic field and bias, and the way in which the plasma was started determined which of them was present.[149] Inductive discharges change between two modes, and the current at which this happens depends on whether the current is being raised or lowered.[150,151] In reactive sputtering, the same flow of reactive gas can correspond to a clean or to a covered target, depending on whether the flow was raised or lowered.[152,153] In the examples with two stable states, two research teams could use exactly the same settings and still obtain different states, because one raised the current or the flow and the other lowered it.

The same two situations can also be found in fluid dynamics and materials science. For example, up to 25 different flow patterns were observed between two cylinders at one speed of rotation.[154] Several states persist even in strongly turbulent flows,[155,156] which has been described as a type of memory effect.[156] Sand piles of the same shape have a pressure minimum or a pressure maximum under the tip, depending on whether the sand was poured from a funnel or rained from a sieve.[157] A polymer glass that has just reached its equilibrium volume does not always remain at this volume.[158] Samples with different thermal histories can have the same temperature, pressure and volume at one moment and still change differently afterwards.[158] In the flow and in the sand pile, the pattern or the pressure distinguishes the possible states. The glass is the harder case, because the three observed quantities do not contain the variable in which the samples differ.

# III. MACHINE LEARNING: A UNIQUE ANSWER FROM AN INCOMPLETE OBSERVATION

Machine learning can predict or reconstruct the state of a system, and its result is usually a unique state. The problem is whether this unique result is the real state. Only real data can show whether a machine learning model describes a real system, and these data have the gaps of Sec. II. Training data from a simulation carry its assumptions instead (Sec. I D). The algorithm chooses a state that the data do not determine (Fig. 4). It usually returns one complete state, without a mark that distinguishes the measured part from the chosen part. In this section, we will demonstrate the missing information through physics-informed machine learning algorithms.

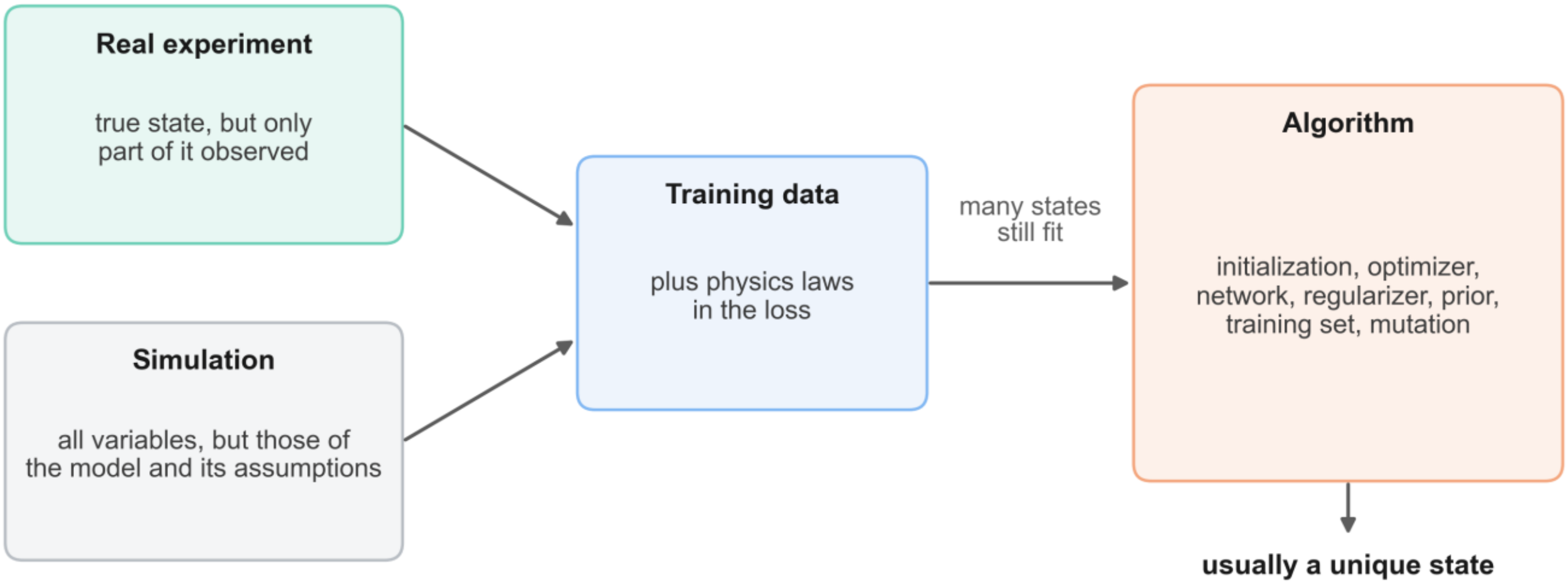

**FIG. 4.** From the experiment to a unique state. If many states still fit the training data and the laws, the algorithm makes the choice.

## A. How machine learning selects among admissible states

### *1. One input gives one output*

Let $y$ be the observation, that is, the set of values that were measured, and let $u$ be a possible state of the system, including the hidden quantities. The observation is known, and the state has to be determined from it. A neural network is a function that calculates a state from the observation. Between the input and the output, it has intermediate vectors, which are called hidden layers, and their entries are called neurons. These hidden layers are not related to the hidden variables of the system. With two hidden layers, for example, the function is

$$\hat{u} = \mathrm{NN}(y; \theta) = W_3 \, \sigma[W_2 \, \sigma(W_1 y + b_1) + b_2] + b_3 \tag{2}$$

where $\hat{u}$ is the returned state, $W_1$, $W_2$ and $W_3$ are matrices of weights, $b_1$, $b_2$ and $b_3$ are vectors of constants, and $\sigma$ is a fixed function, called the activation function, for example the hyperbolic tangent. All weights and constants together are called $\theta$. Each step in Eq. (2) is a multiplication, an addition or the fixed function. As soon as $\theta$ is fixed, one input therefore gives exactly one output. A larger network only has more steps of the same kind. The number and the arrangement of the steps are called the architecture.

The training determines $\theta$. It minimizes a number, which is called the loss. If the states $u_j$ that belong to $J$ inputs $y_j$ are known, the usual loss is the mean squared error

$$L(\theta) = \frac{1}{J} \sum_{j=1}^{J} \left| \mathrm{NN}(y_j; \theta) - u_j \right|^2 \tag{3}$$

The training reduces it in small steps against its gradient. The simplest rule of this kind, called gradient descent, is

$$\theta_{k+1} = \theta_k - \alpha \, \nabla L(\theta_k) \tag{4}$$

where $k$ counts the steps and $\alpha$ is the size of a step. This rule is deterministic as well. The same data, the same initial value $\theta_0$ and the same order of the calculation lead to the same final $\theta$. The result of such a network is thus unique by construction, whether or not the data determine the state. A method that draws random numbers for its answer returns one state for each draw, and some methods return several states by design (Secs. III A 2 to III A 4).

The observation, however, does not guarantee a unique state. To show this, we have to compare a state with the observation. Let $O(u)$ be the values that the instruments of the experiment would measure if the system were in the state $u$. The observation $y$ is one fixed set of measured values, whereas $O(u)$ can be calculated for every possible state. Let $u_0$ be the real state of the system. The system was in this state when the observation was made, so that $y = O(u_0)$ if we can ideally have no error of observation. When $u$ is the real state, in other words $u = u_0$, we should have $O(u)$ equal to $y$. When $u$ is not the real state, in other words $u \neq u_0$, we should have two possibilities: $O(u) \neq y$ or $O(u) = y$. The former means an unreal state gives an observation different from the observation given by the real state, while the latter means an unreal state gives the same observation as the real state can give us. The latter means that we cannot distinguish $u$ and $u_0$ (Sec. I B). For example, if only the pressure of an ideal gas is measured, a state with twice the density and half the temperature of the real state gives the same pressure. The observation contains only the measured values. Because these values are the same for $u$ and $u_0$, the observation cannot distinguish the state $u$ from the real one. All states that agree with the observation and with the physical constraints, which are the physics laws and the boundary and initial conditions, form the set

$$S(y) = \{\, u:\ O(u) = y \ \text{ and } \ u \text{ satisfies the physical constraints} \,\} \tag{5}$$

If this set contains several states, as in the examples of Sec. II, we do not know which of them is the real one. The network still returns a unique state, and this state can even lie outside the set. Consider two laboratories whose systems are in two different states of the set. An algorithm receives the same input from both laboratories and returns the same answer, or the same distribution of answers. If it is always correct in one laboratory, it is always incorrect in the other. No architecture and no computing power changes this, because the information that distinguishes the two states is not in the input.

Moreover, different algorithms can even return different states for the same scenario (when trained with the same dataset and then tested with the same input). Each training run ends with its own weights, which depend on the architecture, the loss, the initialization and the training data. Two trained networks are thus two different functions. For the same input they can return two different results, although each network returns a unique state. Published studies show this for algorithms that had learned from the same simulated data.[159–161] Three types of networks derived the cross sections for electron collisions of a gas from its transport coefficients.[159] For argon, which had been excluded from the training, only one type returned the deep minimum of the cross section at the correct low energy, with a small error in the value of the cross section at this minimum.[159] The wake of a cylinder in a flow was reconstructed from two sensors on its surface.[160] A very simple neural network and a support vector method returned it with errors of about 1% and 6%.[160] A larger neural network and a random forest returned wrong vortices, with errors of about 47% and 61%.[160] The settings of all four had been tuned for five sensors.[160] The electron pressure in magnetic reconnection was predicted by a method based on decision trees and by a neural network.[161] At individual test points the decision trees were better, but in a complete region they returned two components of the pressure that were too small by up to almost two orders of magnitude, and the neural network was closer to the correct values.[161] Even the same algorithm can return different results. For the flow in a square cavity, five networks with identical settings and different random initializations returned two different kinds of flow.[162] Because the input and the data or equations were the same, the differences between the results can come only from the algorithms and their random initialization. Therefore, in our view, each algorithm chooses, in its own way, the part of the state that the data did not determine.

The question is which of these results is correct. In these studies, the true answer was known, because all data had been calculated. In a real experiment it is not known, and the algorithms cannot distinguish a correct result from an incorrect one, because each algorithm returns both in the same way. A comparison with the observation helps only in part. It excludes a result that does not agree with the observation, but it cannot distinguish two states of the set in Eq. (5).

Which part of an algorithm makes the choice when several states agree with the data and the laws? The main cause is the same in all methods. Some changes in the hidden state do not change the observation. The data cannot distinguish states that differ only by such changes, so that the rule of the algorithm selects one of these states. Fig. 5 shows this for the smallest possible example, one observation and two hidden quantities. The rules are described below and summarized in Table II.

### *2. Training a network: starting point, architecture and loss*

To show the effect of the starting point, we apply Eq. (4) directly to the two hidden quantities of the example shown in Fig. 5. The observation contains only the combination $x_1 + 2x_2$, and the gradient of the squared error always points along this combination. The other combination, $2x_1 - x_2$, never appears in the gradient, and no training step changes it. If the training starts at the point (0.6, 0), this combination is 1.2 before the training and still 1.2 at the end point (0.68, 0.16). If it starts at zero, the combination stays zero, and the end point is (0.2, 0.4). For a linear problem like this one, gradient descent with small enough steps thus converges to the solution that is closest to its starting point.[163,164] The part of the state that the data do not determine is the initial guess, and it is returned as if it had been measured. Other training rules (optimizers) choose the steps in another way. The widely used Adam method rescales the step of each variable separately and can end at a different solution of the same equations,[165] here at (1/3, 1/3) if it starts at zero. A very wide neural network behaves in a similar way. The parts of its error that the data do not constrain do not decrease at all,[166] so that a part of the random initial function remains in the trained network.[167]

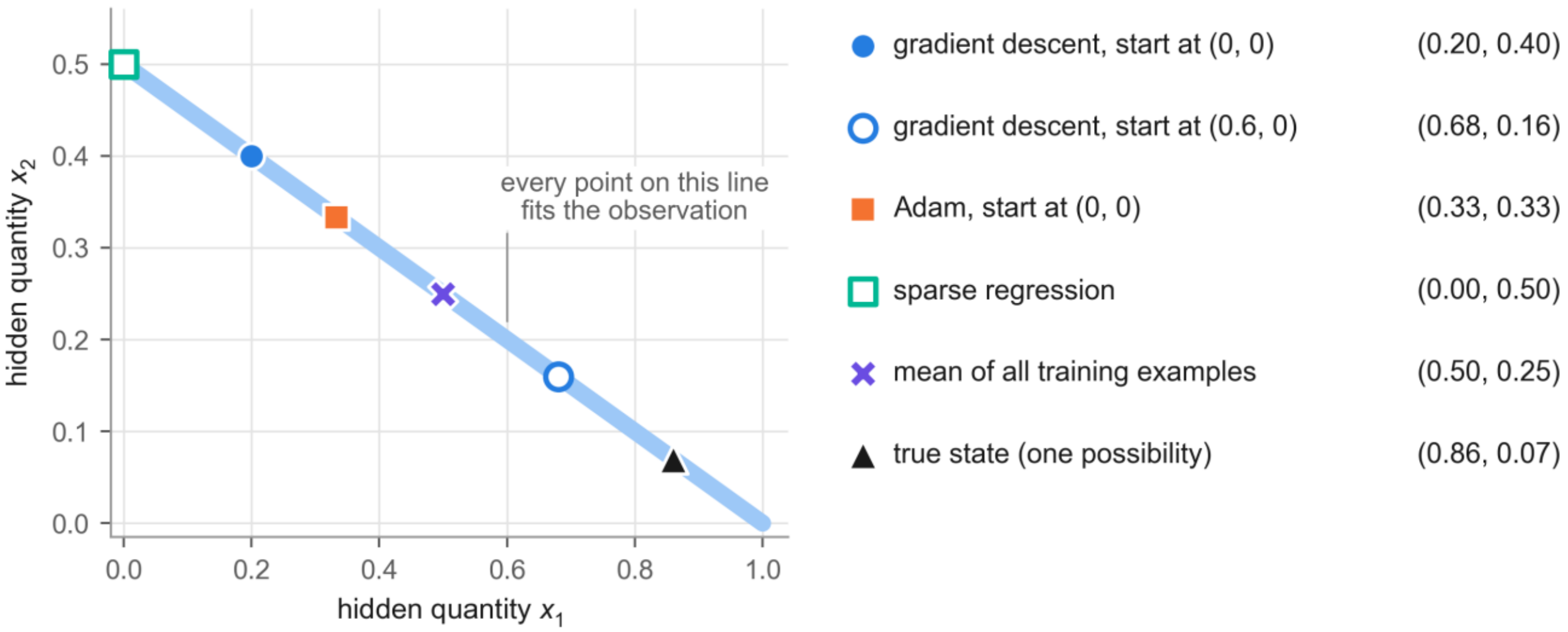

**FIG. 5.** Example: One observation and many possible states. The observation is $x_1 + 2x_2 = 1$, and both hidden quantities are non-negative. Every point on the blue line fits it exactly. Each method returns one point, for the reason given in Table II. “Sparse regression” minimizes $|x_1| + |x_2|$. “Mean of all training examples” is the answer of a network that was trained with a squared error on examples distributed evenly along the line. The triangle is one possible true state; no method has information that would select it.

The architecture determines which patterns are learned quickly. Networks learn smooth components before rapidly varying ones, which is called spectral bias.[168] For a plasma this means that a smooth profile returned by a network is no evidence that the real profile is smooth. The edge of a sheath or an ionization front may simply not have been learned. The architecture also fills gaps. An image network that has not been trained on any other image and is fitted to a single damaged image completes the missing part with natural-looking content, which was never measured.[169] A matrix that is written as a product of two factors tends, when trained from small initial values with small steps, to a solution with few independent patterns.[170] The loss mentions none of these preferences. They are called implicit biases,[163,170] and they act like additional constraints that are not stated explicitly.

In a physics-informed neural network (PINN), the loss also contains physics.[171,172] Unlike in Eq. (2), the input of the network is not the observation but a position and a time, and the network returns the unknown fields $u$ there. The observation enters only through the loss. Unknown coefficients $\lambda$ of the governing equations can be trained together with the network.[171] In its simplest form, the loss is[171,172]

$$L = w_{\mathrm{d}}\langle|O(u) - y|^2\rangle + w_{\mathrm{f}}\langle|F(u, \lambda)|^2\rangle + w_{\mathrm{b}}\langle|B(u)|^2\rangle \tag{6}$$

The first term is the mean squared misfit between the observed data $y$ and the values $O(u)$ that would be observed if the fields were $u$. During the training, the network returns fields for which $O(u)$ still differs from $y$, and the training decreases this difference. The first term is zero only if $O(u) = y$, which is the condition that the returned fields would give exactly the measured values (but we cannot say that $u = u_0$ as discussed above). The other two terms are the physical constraints

$$F(u, \lambda) = 0 \text{ and } B(u) = 0 \tag{7}$$

where $F$ stands for the physics laws, such as the conservation of mass, momentum and energy, written with all terms on one side, and $B$ stands for the boundary and initial conditions. The values of $F$ and $B$ for the fields that the network returns are called residuals. They measure how far the physical constraints are violated at a chosen set of check points. The numbers $w_{\mathrm{d}}$, $w_{\mathrm{f}}$ and $w_{\mathrm{b}}$ determine the relative importance of each term and are called the weights of the loss. In this way fields and coefficients that were never measured are obtained together with the measured ones.[173] This is the main advantage of such a method. A trained PINN gives one value for each position and time, so that it returns a unique state as well. The number of physical constraints also affects which state is returned, because each additional constraint can exclude states.

The terms of this loss add a further preference, because each of them is learned at its own speed. Often the residuals of the equations decrease quickly, while the boundary values are learned last.[174] However, the boundary values and the data are what make the solution unique. Without them, the equation has many solutions, and the network first converges to one of these solutions.[175] The weights of the loss are meant to correct this. For a simple equation, the error was 24% with equal weights and 0.16% when the boundary term was weighted 100 times more.[174] The best weights, however, change with the length and time scales and with the size of the region.[176] The check points matter as well. In a test with a moving wave and 1000 check points, the error was 108% with fixed points and 1.4% when the points were drawn anew in every step.[177] In the tests with other weights or other check points, the equation and its solution stayed the same, and only a setting without a physical meaning was changed. Such settings can therefore determine how far the returned state is from the correct solution, although they contain no information about the system.

If a nonlinear problem has several separate solutions, the starting point determines which of these solutions is reached. For an equation with two known solutions, 1000 networks with different random initializations divided into two groups, one for each solution.[178] In larger tests, the fraction that found the second solution was between 0% and 35%, depending on the size of the initial weights and of the network.[178] An ensemble of networks can therefore be used intentionally to find several solutions.[178] For another equation, 2, 8 and 11 solutions were found when the standard deviation of the random initial weights was 0.2, 0.5 and 1, respectively.[178] In a plasma model, a change of the optimizer can lead to a wrong state without a warning from the loss. In a preliminary version of a PINN for a Hall thruster, a second optimizer was added after the first one.[179] In one run, the discharge current settled at 7.3 A, although the operating point was 5.4 A, and the loss continued to decrease.[179] Three random initializations of the later reference model, in contrast, gave errors that agreed within about 1.6%.[179] These examples are of two kinds. For each of the two equations, all solutions satisfy the equation, so that the loss cannot distinguish these solutions. For the thruster, the comparison with the known current revealed the wrong state. For a hidden quantity, there is no such comparison.

### *3. Preferences that are stated*

Other methods state their preference explicitly. Tikhonov regularization adds a penalty to the misfit and thereby prefers a smooth state or one close to a reference.[180,181] Other rules prefer the state with few active elements or with the largest entropy.[181,182] The last rule refers to the entropy of the reconstructed profile itself, not to the entropy of our knowledge in Eq. (1). A Bayesian method combines the data with a prior distribution, which states how probable each state was considered before the data were seen. Regularization and the Bayesian method are based on the same idea.[183] If the errors are normally distributed, the penalty is the negative logarithm of a prior, and the regularized state is the most probable state of the Bayesian calculation.[183] The complete Bayesian calculation returns a distribution of states instead of a unique one, also with neural networks.[184,185] In a simple test with a true coefficient of 0.7 (simulated data with strong noise), an ordinary PINN gave 0.59 without any warning, and a Bayesian one gave $0.67 \pm 0.06$.[184] For a flow with three vortices, a Bayesian calculation from the pressure at 11 sensors (simulated data) found two states that, for one arrangement of the vortices, could not be distinguished without other knowledge.[186]

Where the data give no information, the stated rule determines the result. Five such methods were applied to the same spectra of fast ions in a tokamak (a ring-shaped fusion device).[187] The question was how many ions a sudden relaxation of the plasma (a sawtooth crash) drives out of the center.[187] For ions with a clear velocity component along the magnetic field in the direction of the plasma current, all five gave between 30% and 40%.[187] For ions that move mainly across the field, one method disagreed with the other four.[187] For ions that move against the current, of which there were few, no amount could be determined.[187] In low-temperature plasmas, the electron energy distribution is obtained from the current of a Langmuir probe with the same kind of method.[188] The regularization improves the result as a whole, but it typically distorts the distribution at high and at low energies.[188] In a test for the X-ray cameras of the TCV tokamak (simulated data), 4800 image points were reconstructed from 100 lines of sight, with noise of only 1%.[183] One parameter of the smoothness rule was varied.[183] The error of the image changed by more than two times, while the total radiated power was correct to within 1% in all cases.[183] A quantity close to the measured one can thus be correct while the local profile is not. In these examples, the data largely determine one part of the result, such as the ions that move with the current, the middle of the energy distribution or the total power. The other part, such as the ions that move mainly across the field, the ends of the energy distribution or the individual image points, also depends on the rule. The result alone does not distinguish these two parts. This distinction needs a separate estimate of the errors, as was made for the fast ions.[187]

A worse case is when several parameters compensate each other. A published X-ray scattering spectrum of compressed beryllium was reproduced equally well with a temperature near 40 eV and with one near 0.15 eV, with densities of about 3.4 and more than 7 $g/cm^3$.[189] A curve through measured points needs a rule as well. A Gaussian process, a Bayesian method for curves, states it as an assumed mean profile and an assumed smoothness. For temperature data from the edge of a tokamak, three different mean profiles were tried.[190] All fits agreed well with the data, but the gradients differed, and the data could not distinguish the correct gradient from the others.[190] Transport models need exactly this gradient. In the beryllium example, the data determine only a combination of temperature, density and ionization, and in the tokamak example only the values at the measured points. The reported temperature or gradient therefore depends on the rule[189,190] and can deviate from the real one.

Sparse and symbolic regression state a different preference. They search for an equation and usually prefer the shortest one that fits. The same field can solve several equations, however. A single traveling wave of the Korteweg–de Vries equation, a nonlinear equation for water waves, also solves a much simpler linear equation, and the search returns the simpler one.[191,192] In simulations of plasma waves, some coefficients of the learned formula for the electron heat flux depended on the time window of the training.[193] The formula from the growth phase of an instability left about 1% of the variation unexplained in this phase, but 5% to 10% in the later phase.[193] A search for scaling laws of the energy confinement time in tokamaks led to formulas other than the customary power laws, and the authors ask for better data to choose among the very large number of possible models.[194] The search asks only that an equation agrees with the data that were used, such as a single wave, one phase of an instability or the existing devices. Several equations can agree with these data, and the choice of the shortest equation is a preference of the method and not an observation. An equation that is returned need not be the one that the real system obeys.

### *4. Preferences that are learned from examples*

A network trained with a squared error on many examples returns the mean of all states that belong to the same input.[195] If two states fit the observation, their mean does not necessarily fit it.[195] In the design of stellarators, several sets of parameters give the same plasma properties, and some parameters appear with opposite signs.[196] Their mean is near zero and can lead to a bad design.[196] The authors therefore used a network that can return several solutions.[196]

Generative models are networks that produce new examples similar to those they were trained on. Many of them turn random numbers, called noise, into an image or a field. They complete a sparse observation with features that were common in their training examples.[197] They avoid the mean of two states,[198] but the state that they return can look realistic without being the true state. They can also return several states for the same observation. In a test with a simulated turbulent flow, a generative model combined with the flow equations found two separate groups of flow states, and some scattered ones, that agree with the same sparse sensor data.[199] With many training examples, two models trained on completely separate sets of images turned the same noise into almost the same new image.[200] The authors take this as evidence that both have learned the same distribution of images.[200] In our view, agreement between two such models shows that they share a learned preference, but not that a completed part is correct. In tomography, a false structure in the completed part is called a hallucination.[201] It can arise when the preference of the method is wrong for the part of the object that the instrument cannot observe.[201] An error in this part does not change the data, and so the data cannot correct it.[201] It has been proved that a method which recovers a detail in this part of one object must wrongly add the same detail to an otherwise identical object that does not have it.[202] In plasma tomography (synthetic data), a bright spot at the wall, which also occurs in the real machine, was not included in the reconstruction, because the training images contained no structure of this kind.[203] The calculated uncertainty was noisier than usual, but it did not mark the missing spot.[203] The features that a generative model adds or excludes depend on its training examples. In both cases, the completed state looks plausible, because it resembles the training examples, but it may not agree with reality.

### *5. Preferences of an evolutionary search*

An evolutionary algorithm works with a population of candidate states. The candidates are changed at random (mutated), and the best of them survive. One might expect that this avoids the problem, because many states are present at the same time. In the end, however, usually the fittest member is reported. Without mutation, a finite population whose members are selected at random according to their fitness always ends with copies of a single candidate, whether or not other solutions exist.[204] With mutation, the search can also have a preference. A high fitness means a small loss, so that this preference can be understood from the mean loss of the mutated copies of a state. A mutation changes the state $u$ to $u + \varepsilon$. The random changes $\varepsilon_i$ of the individual quantities $u_i$ are independent of each other. Each of these changes has a mean of zero and, if the quantities are scaled suitably, the same standard deviation $\sigma_{\mathrm{m}}$. We expand the loss $L$ for small changes and average it over all mutations. The terms with the first derivatives vanish, because the mean of each change is zero, and the terms with the mixed second derivatives vanish, because the changes are independent. The mean loss of the mutated copies is then

$$\langle L(u + \varepsilon) \rangle \approx L(u) + \frac{\sigma_{\mathrm{m}}^2}{2} \sum_i \frac{\partial^2 L}{\partial u_i^2} \tag{8}$$

The second term contains the curvature of the loss, that is, the sum of its second derivatives. If two states have the same loss, the mutations increase it on average less for the state with the smaller curvature, so that the copies of this state tend to survive more often. The search therefore tends to prefer the state that tolerates mutations best, although the other one fits equally well. This result is not new. A more general form of Eq. (8) is known in robust optimization, where it gives the average quality of a design under small random changes.[205] In biology, theory and simulations have shown that, among genetic sequences of equal fitness, a large population tends to concentrate at those that tolerate mutations well.[206] For an idealized model with an infinite population, it has been proved that a flat maximum of the fitness wins against a sharp one of the same height.[207] Another model of mutation and selection has shown that, among states of equal fitness, evolution drifts toward regions of smaller curvature.[208] In competitions between self-replicating computer programs at a high mutation rate, programs with a lower but flatter maximum of the fitness even won against programs with a higher one.[209] An evolutionary algorithm that adjusted the weights of neural networks also preferred solutions whose performance changed little when their weights were mutated.[210] In the same study, the solutions of a second evolutionary algorithm with smaller mutations were significantly less tolerant.[210]

The consequence for hidden states can be seen if the loss is the squared misfit between $y$ and $O(u)$ and the state fits the observation exactly. The second term in Eq. (8) is then equal to $\sigma_{\mathrm{m}}^2 \sum_i |\partial O / \partial u_i|^2$. This term is smallest for the state around which the values $O(u)$ change least. In this sense, the preferred state is the one

that the observation determines least precisely. In our view, this preference resembles Occam’s razor, the rule that the simplest explanation is preferred, because the quantities of such a state need less precise values to fit the observation. It is nevertheless a property of the algorithm and not evidence that this state is the real one.

A simple example is the breakdown of a gas between two electrodes. The breakdown voltage depends on the product of the gas pressure and the gap length, and this dependence, which is called the Paschen curve, has a minimum.[211] Every voltage above the minimum therefore belongs to two values of this product. For a constant yield of secondary electrons, a voltage of 1.5 times the minimum voltage belongs to 0.52 times and to 3.3 times the product at the minimum. Both values fit the voltage exactly, but the voltage changes much more steeply around the smaller one, so that the curvature of the loss is about 480 times larger there. We tested this case with 1000 searches for each of three sizes of the mutations (standard deviations of 0.01, 0.03 and 0.1 times the product at the minimum). Each search had 10 candidates and 40 mutated copies in each of 200 generations. The initial population contained both values in equal numbers, with small random errors (standard deviation of 0.01 in the same unit). For each size, all 1000 searches returned the larger value when the best mutated copies replaced the states from which they were made. When these states were also allowed to survive, at least 999 of the 1000 searches returned the larger value. If the real value is the smaller one, these searches are wrong, although they reproduce the voltage. A related effect may have contributed to the result of a search for the crystal structure of an organic molecule, in which only one of six runs with different settings generated the structure known from experiment.[212] The authors name two possible reasons.[212] The energies calculated during the search may not have been accurate enough, and the real structure probably lies in a narrow well of the energy, while the layered structures of most other candidates lie in wider ones.[212]

**TABLE II.** How common algorithms select a state when several states fit, and the typical consequences.

| Algorithm | What selects the state | Typical consequence | Published example |
| --- | --- | --- | --- |
| Gradient descent, including PINNs | Starting point; optimizer; weights and check points in the loss | The unobserved part of the state comes from the starting point and the optimizer | Two groups of networks for one equation[178] |
| Network architecture | Smooth or simple patterns are learned first | Sharp structures are missing; gaps are filled | Spectral bias;[168] completed image[169] |
| Regularized inversion | Stated preference: smooth, small, sparse, or largest entropy | Where the data give little information, the rule determines the state | Five methods for one ion distribution[187] |
| Bayesian inference, Gaussian process | Prior distribution, including the assumed smoothness | Where the data give no information, the prior is returned | Three assumed mean profiles, different gradients at the edge of a tokamak[190] |
| Sparse or symbolic regression | List of candidate terms; simplest formula | May fail outside the observed range | Several formulas for the confinement time of tokamaks[194] |
| Regression with squared error | Mean over the training examples | The mean is not necessarily a solution | Stellarator designs with parameters of opposite sign[196] |
| Generative model | Features that were common in the training set | Unusual features can be excluded, and common features can be added | Missing bright spot in plasma tomography[203] |
| Evolutionary algorithm | Tolerance to mutation (small curvature of the loss); random selection | The state that the observation determines least precisely can be preferred | Neural networks that tolerate mutations of their weights[210] |

## B. Why the unique state can differ from the real one

Every rule in Table II is legitimate, and some rule is necessary if a unique state is to be returned. The mistake is to interpret the result as if the experiment had determined it. If the training itself works, the unique state can still be unreal for two reasons. Either the data from which the algorithm learns are wrong or incomplete, or the physical constraints allow several states or are wrong themselves. A unique state can be returned in all these cases, and the algorithm usually gives no warning.

### *1. Wrong labels can lead to a unique but unreal state*

In supervised learning, a network is trained with pairs of inputs and correct answers, called labels. In principle, the training in machine learning does only one thing: it reduces the distance between the output of the network and the label. If the labels are wrong, inaccurate, or incomplete, the network can learn the error as well, and a good score only confirms the agreement with the labels rather than with the actual reality. Random errors can average out if there are enough labels, but systematic ones remain. The error of the labels can thus lead to a unique state that is not the real one. The labels have three usual sources, and each of them can introduce an error.

The first source is another instrument. The network then learns to imitate this diagnostic, including its model and its errors. A regression was trained on 342 sets of helium line ratios, with probe data as labels.[213] It reproduced the probe values for a condition that had not been used in the training.[213] A physical model of the excited states, applied to the same line ratios, gave a central electron temperature about three times higher, which the authors regard as too high.[213] The same observation thus leads to two different temperatures, and the regression can only return the one that agrees with its labels. The label can also come from a reconstruction code. A network that reconstructs the magnetic equilibrium of a tokamak from signals outside the plasma was trained on results of the standard code.[214] The authors note that the correctness of these results lies outside their study.[214] Such a network keeps the systematic errors of the method that supplied its labels. For the helium lines, the difference was noticed only because a second method was applied to the same signal, and this difference alone does not show which of the two temperatures is correct. For the tokamak, an error of the standard code would not lower the score of the network, because the score compares the network only with this code.

The second source is a simulation. Hidden quantities usually have no measured labels, and simulations supply them instead. The network then inverts the simulation and not the experiment. An example is the electron energy distribution of an argon discharge, predicted from 15 emission lines and the gas pressure after training with 86 particle simulations.[215] The test with simulated spectra was successful.[215] With measured spectra, one of two models still gave a reasonable energy distribution up to about 20 Pa, but the electron density, predicted by a separately trained model, lost its dependence on pressure.[215] An effect that a simulation neglects can also lead to a feature that does not exist in reality. The profiles of density, temperature and velocity in a solar flare were inferred from two spectral lines by a network trained on 81 simulated flares.[216] For a real flare it returned a velocity that oscillates strongly with height.[216] The authors suggest that the network produced in this way the width of the lines that was missing from the simulations.[216] The opposite happens as well: a state that the simulations do not contain is usually not returned by the network. Before it was corrected with real shots, a network trained on 92,000 two-dimensional simulations of fusion implosions predicted an elongated hot center for all ten real shots, while the measured shapes ranged from slightly elongated to strongly flattened.[217] In all three examples, the algorithm knew the relation between its input and its output only from the simulations. A gap in the simulations can therefore appear as a missing trend, as a false feature, or as a shape that hardly changes. A test with simulated data cannot show this, because the same gap is present in the test.

The third source is a database. A regression model for the rate coefficients of plasma reactions was trained on 9470 reactions from four databases.[218] About one in ten of them carries the same value, which goes back to a single reaction and was copied by analogy.[218] For certain reactions, the databases contain values that differ by more than ten orders of magnitude.[218] The algorithm treats an estimate and a measurement as equally good labels, and it returns a unique rate in both cases.

### *2. Correct but incomplete data*

Even if every label is correct, the result can be unreal, because the training set chooses between the states that fit the same input (Sec. III A 4). A good example is an earlier study of the task of Sec. III A 1, the derivation of cross sections for electron collisions from the drift and diffusion of electrons in a gas (simulated data).[219] The network had been trained on mixtures of the cross sections of known gases.[219] With the other cross sections given, the most important one was correct to within 4% for helium.[219] For argon, the value at the deep minimum of the cross section was more than twice as large as the true value, because no training gas had such a deep minimum.[219] The authors point out that the method returns only one solution although many would be plausible.[219] The same method was thus correct for one gas and wrong for another, although all its labels were correct, and its result does not distinguish these two cases.

The training data can also be too few for the number of unknowns. To find the important reactions in an $N_2$-$H_2$ plasma, 160 weights, one for each reaction, were fitted to the final fractions of 29 species from one simulation.[220] The loss became very small, and about 60 reactions kept a positive weight.[220] The training thus returned one list of reactions, but the authors state that 29 values cannot determine 160 unknowns.[220] Finally, the label itself can be one of many possible ones. A formula for the anomalous collision frequency in Hall thrusters was learned from profiles that had been adjusted until a simulation agreed with the experiment,[221] and such profiles are not unique themselves [Sec. I D, Fig. 2(c)]. In a later study, a learned formula matched such a profile better than a formula from theory.[46] In the full simulation, however, it gave a discharge current of 31 A, twice the 15 A of the reference simulation, and the formula from theory gave 20 A.[46] The authors name the non-unique profile as one of three possible reasons for the deviation.[46] The training itself was successful in both cases, because it compares the result only with the given values. The problem became visible only when the unknowns were counted or when the learned formula was used in a full simulation.

### *3. Physical constraints that several states satisfy*

Physical constraints exclude only the states that violate them. If several states fit the observation and satisfy the constraints, all terms of Eq. (6) are small for each of them, and the PINN cannot distinguish them. This happens in two ways. In the first, the equations do not contain the hidden quantity on its own, but only as a gradient, or in a product or a sum with another unknown. Many values then give exactly the same residuals, and no training can distinguish these values. In identifiability theory, this case is known as structural non-identifiability.[11,12] The conservation of momentum contains only the gradient of the pressure. In the first studies with PINNs (simulated data), the inferred pressure was therefore correct in its shape but shifted by an unknown constant.[171,173] For a simulated tokamak edge, the electric potential was recovered from density and temperature only up to a constant, which changed from one training run to the next.[222] With real data from the JET tokamak, the absolute magnetic flux could no longer be determined when the sensors for it were removed, although the magnetic field and the normalized flux hardly changed.[223] In all three cases, the shape of the hidden field was determined correctly, which shows that the training itself was successful. Whether the undetermined constant is important depends on the quantity of interest. The motion of an incompressible flow depends only on pressure differences, but the density of a gas depends on the absolute pressure.

Products and sums are harder to notice. For averaged flow equations (simulated data), a network can return only the difference between the pressure and one part of the forcing by the velocity fluctuations.[224] In a model of atomic layer deposition (simulated data), the rate constant of adsorption appears only multiplied by the unknown concentration of the gas at the wall.[225] The starting values 0.001, 0.01 and 0.1 m/s led to 0.010, 0.038 and 0.059 m/s, while the true value was 0.010 m/s.[225] For heat conduction in a non-uniform material (simulated data), the temperature at the sensors was matched very well by different maps of the conductivity.[226] The conductivity appears only multiplied by the temperature gradient, and the temperature was known only at a few sensors in the fluid around the material.[226] For a laser-plasma accelerator, networks trained on simulations returned two competing solutions for about two thirds of the simulated electron beams.[227] Both solutions have nearly the same product of the pressure and the squared laser amplitude, so that a weaker laser is compensated by a higher pressure.[227] A test of both solutions with a second model selected the correct one in only about half of the cases.[227] Transport coefficients are another typical case in plasmas. For the radiation belts of the Earth, the best five of 20 trained networks returned different coefficients for drift and diffusion, although all five shared the large-scale features.[228] In our view, one reason is that a single equation, the balance of the number of electrons (the Fokker–Planck equation), contains both unknown coefficients. The measured change of the electron density in phase space determines only the sum of the drift term and the diffusion term, so that a change in one coefficient can partly be compensated by a change in the other. At the edge of a stellarator plasma, the heat conductivity depends on reference values at the boundary, which the authors estimated from the heating power.[229] The equations and the observation determine at best the sum or the product, but not its parts. The individual parts then depend on other choices, for example on the starting value, on the random initialization of the network, or on a prescribed value.

In the second way, there are enough equations, but the observed quantities may still depend only weakly on the hidden one. A large error of the hidden state then increases the loss only slightly, and the training hardly corrects it. In identifiability theory, this lack of information in the data is known as practical non-identifiability.[12] In a turbulent swirling jet, two of the three measured mean velocity components were given to the network, and four equations were available for the three remaining unknowns.[230] The third velocity component was still clearly overestimated far from the nozzle, until a measured profile of it was added.[230] A plasma example is a Hall thruster. A PINN returned 11 coupled fields from probe profiles of three of them.[179] It matched the potential within 1.7%, the electron temperature within 7.3% and the ion density within 20.5% (root-mean-square errors).[179] A separate balance showed that, in the same solution, about six times as much propellant entered the channel as was actually supplied.[179] The cause was a wrong inflow that had been set at the boundary,[179] and the good fit did not reveal it. The electron transport across the magnetic field, a central question for these devices, was not determined either. With and without an additional collision term (the allowed range of one electron velocity was changed at the same time), the mean ratio of the cyclotron frequency to the collision frequency was 119 and 6696, while the fit to the three measured fields changed by 4% or less.[179] When the inflow was corrected and particle balances were imposed, among other changes, the solution conserved particles within 2%, but it fitted all three measured fields worse.[179] Only 43% of the points of the ion density were then within 50% of the measured value, instead of 98%.[179] In both examples, the quantities given to the network did not correct the hidden ones. In the thruster, the fit alone would even have preferred the state that violates a law.

#### *4. A wrong physical model that fits well*

The most dangerous and misleading case is a wrong physical model that fits the observation. It can be described in general. In a PINN, the form of the law is given, while the hidden fields in $u$ and the coefficient $\lambda$ are free, which means that the training may change them. Let $F$ be the physics laws as the researcher writes them, and $G$ the part that is missing from them, which is also called the model discrepancy.[231] This part can be a process that has been overlooked, or the difference between the real form of a law and the assumed one. The real state $u_0$ and the real coefficient $\lambda_0$ obey

$$F(u_0, \lambda_0) + G(u_0) = 0 \tag{9}$$

but the PINN is trained with $F$ alone. The error of the model remains undetected if the wrong model has a solution of its own, a state $u'$ and a coefficient $\lambda'$, that gives the same observation,

$$F(u', \lambda') = 0 \text{ and } O(u') = O(u_0) = y \tag{10}$$

If this solution also satisfies the boundary and initial conditions, all terms of Eq. (6) are zero for it, and the PINN can return $u'$ and $\lambda'$ in place of the real $u_0$ and $\lambda_0$. The free quantities have then absorbed the missing part $G$. These can be the coefficient alone, as in the next example, or the hidden part of the state. The result is a unique state and the fit is perfect, so that the researchers may believe in a wrong model without being aware of it.

The decay of the electrons after a discharge has been switched off is a simple example. Suppose that they are lost by diffusion to the walls with the frequency $\nu_{\mathrm{d}}$ and by attachment to molecules with the frequency $\nu_{\mathrm{a}}$, and that both are constant. The electron density $n_{\mathrm{e}}$ then follows

$$\frac{\mathrm{d}n_{\mathrm{e}}}{\mathrm{d}t} = -(\nu_{\mathrm{d}} + \nu_{\mathrm{a}})n_{\mathrm{e}} \tag{11}$$

A researcher who has overlooked the attachment uses the same equation with the diffusion alone. The decay is exponential in both cases, so that the fit is perfect. The PINN returns the sum $\nu_{\mathrm{d}} + \nu_{\mathrm{a}}$ as the frequency of the diffusion. This value is unique and too large, and the good fit seems to confirm that there is no attachment.

Such a case has also occurred in published research. The recombination rate of $\mathrm{H}_3^+$ ions with electrons was derived for years from the decay of plasmas in helium after the discharge had been switched off.[232,233] The reaction that needs a helium atom as a third partner was considered negligible.[232,233] At one helium pressure, however, both reactions lead to the same form of decay, so that no fit can reveal the missing one. Experiments at different helium pressures later showed that the reaction with the third partner is about 100 times faster than expected.[232,233] At 300 K, the coefficient for the reaction without the third partner was then $(4.7 \pm 1.5) \times 10^{-8}$ $cm^3/s$, while an earlier experiment had given $2.3 \times 10^{-7}$ $cm^3/s$, about five times more.[232,233] The missing process was found by an additional observation and not by a better fit.

Machine learning can make the same error. In a test, twenty PINNs were trained with a wrong law for a reaction (simulated data).[231] They agreed on the coefficient within 0.1% and fitted the two observed quantities with errors of 1.7% and 6.9% (less than 0.1% with the correct law), but the hidden reaction rate was wrong by 41%.[231] Another PINN was given nine temperatures from a simulated flow and an equation in which the flow was missing.[234] The real heat conductivity was uniform, but the PINN could add a local peak of adjustable height to it.[234] The PINN matched the temperatures within about 2% of the highest one, but the conductivity was 65% too high in the center.[234] Here the equation was not fully satisfied,[234] and this was the only warning. A similar error occurs when a turbulence model is fitted to an experiment. Three constants were adjusted to the measured vortex of a jet in a crossflow.[235] The strength and the position of the vortex then agreed with the experiment within 5%, and the agreement of velocities that were not used in the fit improved as well, but the model gave almost no shear stress, and it gave nearly the same value for two other stresses that differed by about two times in the experiment.[235] A physical constraint that is not included has a similar effect. A better fit can even be accompanied by a larger error of the hidden quantity. In a study of plasma turbulence (simulated data), a network inferred the function that governs the waves (the Hamiltonian).[236] Without a known symmetry as an additional condition, the loss was only half as large, but the returned function had almost no similarity with the true one.[236] In the first two examples, the free quantities, a coefficient and the height of a peak, absorbed most of the model discrepancy. The error therefore appeared mainly in the hidden quantity and much less in the observed ones. The close agreement of the twenty networks shows in addition that a wrong model can be as reproducible as a correct one.

Two physical models can also fit the same observation. A network trained on 70,000 simulations was used to identify the defect that explains an implosion at the National Ignition Facility.[237] For one shot, two explanations remained, additional heat that was added artificially to the fuel in the simulation, or mixing of fuel and capsule material.[237] They reproduced the X-ray and neutron data almost equally well, apart from the neutron yield, which was excluded from the comparison.[237] The density profiles inside were very different.[237] The authors prefer the mixing because it is physically more plausible.[237] The data that were compared could not distinguish the two explanations, so that this choice rests on a judgment and not on the observation.

### *5. Why the usual signs of success are not sufficient*

In a real experiment the error of the hidden state is usually unknown. Three types of cases are often taken as proof that the returned state is real, without proving it. The first one is a small loss. For example, a PINN was trained on the simulated flow behind a cylinder, with data for only half a period of the vortex shedding.[238] It approached a steady flow and did not continue the vortices.[238] The residual of the equations was smaller for this wrong flow than for a network trained on the correct one.[238] For some equations in many dimensions it has even been proved that the mean residual can be arbitrarily small while the solution is far from the correct one.[239] In a test rig for an oil-well pump, seven hidden quantities were determined from two measured pressures.[240] In one of two test series, the pressures were fitted with mean errors of 0.25% and 3.8%, but the viscosity differed by 120% from the value of a standard formula.[240] In a study with simulated data, the error of the fitted field and the error of the hidden coefficient were practically not correlated.[241] The loss contains only the residuals at the check points and the misfit of the observed quantities. In these studies, a large error or deviation of the state changed neither the residuals nor the misfit much. At best, a small loss shows that a state is possible.

The second one is the agreement of repeated training runs. A repeated training run varies only the random numbers, while the architecture, the observation and the physical model stay the same. In a study of learned atomic forces, eight networks with the same architecture were compared.[242] For an aluminum surface and for water, but not for benzene, the true errors were about ten times larger than the standard deviation of the predictions of the networks.[242] In a diffusion problem with a hidden coefficient (simulated data), the 95% confidence interval of an ensemble of PINNs contained the true value at only about one third of the points.[243] An error that all networks have in common does not contribute to this standard deviation,[242] so that the standard deviation can be much smaller than the true error. The agreement shows that the procedure is reproducible, but not that the returned state is the real one.

The third one is a good score on test data, which are data that were not used in the training. The network can use a feature that is not related to the physics but is accidentally correlated with the answer. The temperature in the divertor of a tokamak (the region where the plasma exhaust meets the wall) was learned from ultraviolet spectra.[244] The authors excluded all discharges with measurable nitrogen or neon emission, because these gases had been used mainly in cold plasmas, and the network could have taken the impurity itself as a sign of low temperature.[244] The test data can also be too similar to the training data,[245] for example when both contain points of the same discharge. This is a widespread problem of machine learning.[245] In a study with laser scattering as the reference, the error of the density was 24% when complete discharges were excluded from the training, but only 12% when individual points were excluded at random.[246] In a later study with more discharge conditions, the two errors were 69% and 17%.[247] Even an unbiased score tests only the quantities that were observed. Many models can predict equally well and differ in their content.[248,249] With enough noise, no method can find the true formula from the data, although predictions within the sampled range can still be good.[250] The test data can share a property with the training data: the link between the impurity and the temperature, the discharge, or the sampled range. A network that relies on this shared property can predict the test data correctly for a wrong reason, and the score cannot reveal this error.

# IV. PERSPECTIVE: PHYSICAL CONSTRAINTS AS INFORMATION

## A. Constraint-resolved entropy analysis

If several states agree with the observation, the missing information has to come from the physics or from the experiment. This leads to a simple question: How much information does each physical constraint supply about the state?

We start from a declared list of candidate states with the entropy $H_0$ of Eq. (1). Constraints are then added one after the other. They are not only the physical constraints of Sec. III, but also observations and assumptions. Each of them can exclude candidates, and the decrease in the entropy of our knowledge is the information that it supplies. If the cells are equally probable, and $N$ of them are left before a constraint and $N'$ after it, the constraint supplies $\log_2(N/N')$ bits. We sort the constraints by their source. We name this procedure constraint-resolved entropy analysis (CREA), because it resolves the total decrease in entropy into the contributions of the individual constraints. It results in the balance equation of physical information:

$$H_0 = I_{\text{laws}} + I_{\text{observations}} + I_{\text{assumptions}} + H_{\text{rest}} \tag{12}$$

where $H_0$ is the opening balance, $H_{\text{rest}}$ is the closing balance (the number of bits that are still missing at the end), $I_{\text{laws}}$ is the information in units of bits provided by the physics laws, $I_{\text{observations}}$ is the information in units of bits provided by experimental measurements, and $I_{\text{assumptions}}$ is the information in units of bits from the user’s statements about this system that no independent evidence supports, such as a guessed coefficient, an assumed energy distribution, or a part of the model that turns a signal into a density (Sec. II B). $H_{\text{rest}}$ is the entropy that these three do not remove. If it is zero, a unique state is left. If it is 3 bits and an algorithm still returns a unique state, the algorithm has chosen this state itself from the remaining ones, for example through its starting point, its architecture or its training set. In the balance equation of physical information, such a “rest” term becomes an entry of its own, which shows how many bits were still missing when the algorithm made its choice. All terms of Eq. (12) describe our knowledge of the system, whereas the real system is always in one unique state. The choice that the algorithm makes leaves only one state in our model of the system, so that the Shannon entropy of this model decreases to zero. However, this choice adds no information about the real system, and it does not show whether the chosen state is the true one. The rest in Eq. (12) therefore stays at 3 bits, which are still missing from our knowledge. Independent evidence in a training set counts as an observation.

Eq. (12) holds exactly, because each step begins with the entropy at which the previous one ended. It refers to the values that were actually observed and not to an average over all possible observations. $H_{\text{rest}}$ does not depend on the order of the steps, but the individual shares do. The order therefore has to be declared, and we suggest that of Eq. (12). The laws come first, because they are known before the experiment. The assumptions come last, so that they are credited only with the bits that the laws and the observations do not supply. This has an important consequence. The entropy that is left after all laws and observations does not depend on the order among them. If it is zero, the evidence alone determines a unique state, and this state is the real one only if these laws and observations are correct. If it is not zero, a unique answer comes from an assumption or from the algorithm.

CREA is a proposal at this stage and not a proven theory. The two examples that follow illustrate how the problem can be approached, and a general formulation of the theory remains future work (Sec. V). The first example can be checked by hand and contains only laws and observations. The second is a simple plasma. It adds an assumption that turns out to be false, and we use it to compare the count with a PINN.

## B. First example: a body on a straight line

A body with a mass of 1 kg moves along a straight line under a constant force. It starts at a known position. Three quantities are unknown: the force $F$, the acceleration $a$ and the initial velocity $v_0$. We list $F$ and $a$ separately, so that the law that connects them can be counted. Each quantity can take eight values: $F = 1, \ldots, 8$ N, $a = 1, \ldots, 8\ \text{m/s}^2$ and $v_0 = \pm 1, \pm 2, \pm 3, \pm 4$ m/s. This gives $8 \times 8 \times 8 = 512$ possible states. If all are equally probable, $H_0 = \log_2(512) = 9$ bits. We now add five constraints as shown in Fig. 6(a). The first one is Newton’s second law, $F = ma$. Of the 64 pairs of $F$ and $a$, only the 8 pairs with $F = a$ remain. There are 64 states left, which correspond to 6 bits. The law has supplied 3 bits, although it determines neither the force nor the acceleration. It only relates the two quantities to each other. The second one is the measurement from a force gauge reading 2 N. Eight states, or 3 bits, are left. Because of Newton’s law, the reading also determines the acceleration to be 2 $m/s^2$, which was not measured. The third one is a snapshot, such as one from a camera, that shows the body at a displacement of $s = 3$ m. It is important that the camera does not provide the history of the displacement. With $a = 2$ $m/s^2$ the body passes this position at some time for each of the eight initial velocities. No state is excluded, and the picture supplies 0 bits. Eight states and 3 bits are left. The fourth one, a speedometer reading at the moment of the picture, shows 4 m/s. It gives the speed at one moment, but not how the speed has changed before. Alone it would also supply 0 bits, because each of the eight states has this speed at some time (with $v_0 = +4$ m/s, only at the start). Together with the picture it supplies 2 bits. The kinematic relation $v^2 = v_0^2 + 2as$, which we take as given and do not count, gives $v_0^2 = (16 - 12)\ \mathrm{m^2/s^2} = 4\ \mathrm{m^2/s^2}$. Two states are left, $v_0 = +2$ m/s and $v_0 = -2$ m/s, which correspond to 1 bit. The last one is a stopwatch that runs from the start to the picture. In the first state the body moves forward from the start. In the second it first moves backward, turns around, and passes the 3 m mark with the same speed as shown in Fig. 6(b). The body reaches this mark after 1 s in the first state and after 3 s in the second. The picture and the speedometer cannot distinguish these two histories. If the stopwatch shows 1 s, a unique state is left and the entropy is zero.

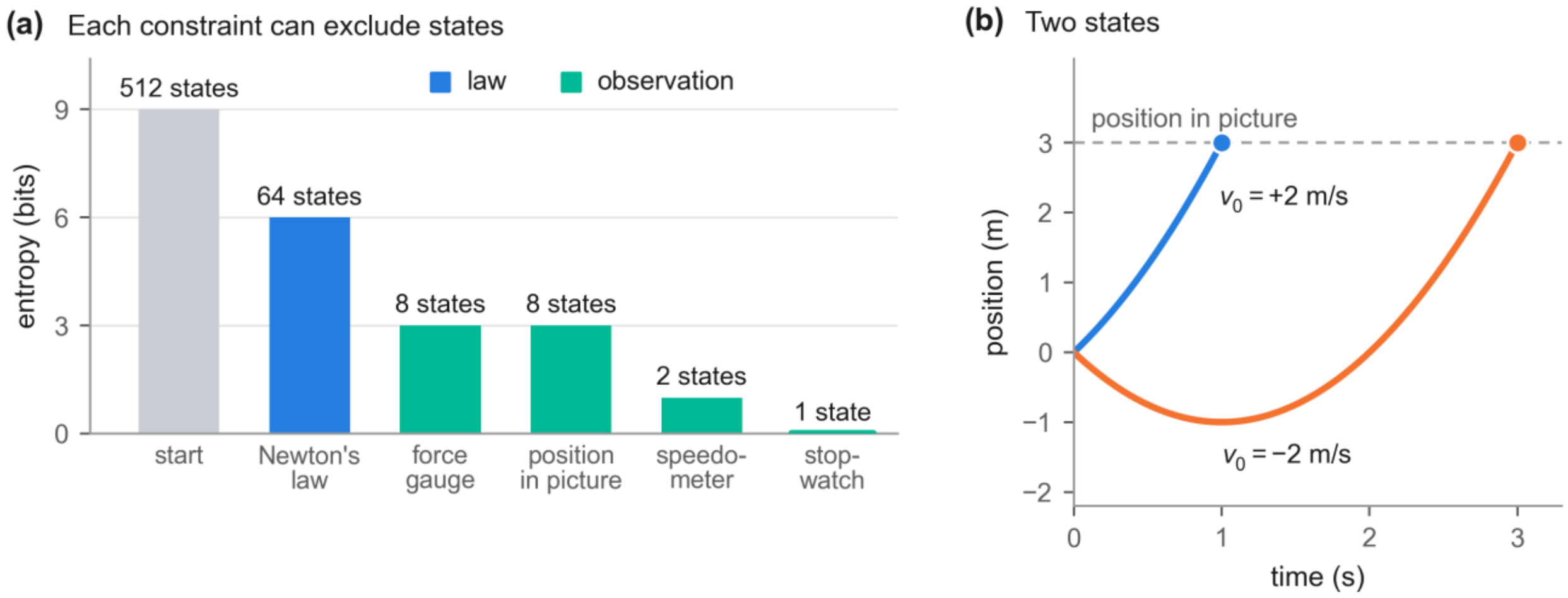

**FIG. 6.** First example: a body on a straight line (mass 1 kg, constant force). (a) Number of possible states and entropy after each constraint (blue: law, green: observations). (b) Motion of the two states that are left after the picture and the speedometer. Both pass the position in the picture, 3 m, with a speed of 4 m/s: the one with $v_0 = +2$ m/s after 1 s (blue), the one with $v_0 = -2$ m/s after 3 s (orange).

What we can conclude from this example is the following. First, an additional physics law does not always supply additional information. Suppose that we also impose the work-energy theorem, $Fs = m(v^2 - v_0^2)/2$. It is a correct law, but it supplies 0 bits, because it follows from the constraints that are already in use. Next, the information bits are not a property of the constraint alone. Newton’s law supplies 3 bits if it is counted first. If it is counted last, after the four observations, it supplies nothing. The picture and the speedometer supply nothing when each is taken alone. Together they supply 2 bits after Newton’s law and the force gauge, but 5 bits if they are counted first. Finally, the choice of variables affects the information attributed to individual physics laws but, in this example, does not affect the remaining uncertainty. For example, excluding acceleration would reduce the initial uncertainty from 9 to 6 bits and eliminate the information contribution of Newton’s law.

## C. Second example: a low-pressure argon discharge

The second example is a spatially zero-dimensional (0D) model of an inductively coupled argon discharge, one of the simplest models of a plasma.[211,251] Such models are also called volume-averaged or global models,[252] because every quantity has a single value for the whole chamber. In this example, we use this discharge twice. First, laws and an observation are added one after the other, as in the first example. Then we ask what a PINN returns when it is given the same laws and the same observation. All data are calculated; none is measured.

A generator sustains the plasma in argon at a pressure of 1.33 Pa and a gas temperature of 300 K. In this example, four quantities are hidden: 1) the electron temperature $T_e$, defined as two thirds of the mean energy of the electrons (1 to 5 eV, 8 cells); 2) the electron density $n_e$ ($10^{16}$ to $10^{18}$ $\mathrm{m}^{-3}$, 8 cells of equal ratio); 3) the fraction $\eta$ of the generator power that the plasma absorbs (0 to 1, 4 cells); and 4) the shape of the electron energy distribution, given by the exponent $x$ defined in Eq. (13) (1 to 2, 4 cells). Except for the density, the cells of a quantity have equal widths. The energy distribution is

$$f(E) = C\,E^{1/2}\exp(-cE^x). \tag{13}$$

Here $E$ is the energy of an electron in eV. The constants $C$ and $c$ are not free. They follow from two conditions: the integral of $f(E)$ over all energies is one, and the mean energy is $3T_e/2$. The value $x = 1$ gives the Maxwellian distribution. The value $x = 2$ gives the Druyvesteyn distribution, which has fewer fast electrons at the same mean energy. Optical spectra of such discharges have been evaluated with this form.[253]

Thus we have $8 \times 8 \times 4 \times 4 = 1024$ cells, or 10 bits. All cells that are left count as equally probable, so that the entropy is the logarithm of their number. A cell is left if it contains at least one state that satisfies all constraints so far. The laws and the observations are assumed to be without error. For this example, we define the real state as $x = 1.6$, $\eta = 0.36$, $T_e = 3.4$ eV and $n_e = 1.24 \times 10^{17}$ $\mathrm{m}^{-3}$. It satisfies the two laws given below.

Two physics laws connect the four quantities. They are the usual equations of a 0D discharge model,[211,254] written for distributions that are not Maxwellian.[251] The first law is the particle balance of the electrons,

$$\frac{\mathrm{d}n_e}{\mathrm{d}t} = n_e \left[ n_g K_{\mathrm{iz}}(T_e, x) - \frac{u_B(T_e, x)}{d_{\mathrm{eff}}} \right]. \tag{14}$$

The first term on the right-hand side is the ionization of argon atoms, with the gas density $n_g$ and the rate coefficient $K_{\mathrm{iz}}$. The second term is the loss of electrons and ions to the walls. The ions leave the plasma with the velocity $u_B$, which follows from the energy distribution, $u_B^2 = 2e/(M\langle 1/E \rangle)$, with the elementary charge $e$, the ion mass $M$ and the average $\langle 1/E \rangle$ over the distribution of Eq. (13). In this 0D example, let us assume that the chamber enters only through one length $d_{\mathrm{eff}}$, set to 18.5 cm. The second law is the power balance,

$$\frac{\mathrm{d}}{\mathrm{d}t}\left(\frac{3}{2}\, e\, n_e T_e\right) = \eta\, p - e\, n_e \left[ n_g K_{\mathrm{iz}} E_c + \frac{u_B}{d_{\mathrm{eff}}} E_w \right]. \tag{15}$$

Here $p$ is the power of the generator per volume of the plasma, set to 85 kW/m$^3$. $E_c$ is the energy in eV that the electrons lose in collisions for each ionization. It contains the ionization itself (15.76 eV), the excitation of atoms (12.14 eV on average for each event[255]) and elastic collisions. $E_w$ is the energy in eV that an electron-ion pair carries to the walls. It contains the energy of the electron and the energy that the ion gains on its way to the wall, mainly from the voltage in front of the wall. This voltage follows from equal fluxes of electrons and ions. The rate coefficients are averages over the distribution of Eq. (13), with published cross sections for argon.[256,257]

Next, the constraints are added in the order of Eq. (12) [Fig. 7(a)]. We take a constant power and a steady state, so that the left-hand sides of Eqs. (14) and (15) are zero. The first constraint is the particle balance. Ionization has to replace the electrons and ions that are lost to the walls. The density $n_e$ cancels, and the law relates $T_e$ to the shape $x$ of the distribution. Of the 1024 cells, 224 are left. The law has supplied $\log_2(1024/224) = 2.2$ bits. The second constraint is the power balance. The absorbed power has to supply the energy that is lost for every electron-ion pair. This law relates $n_e$ to the absorbed power. It leaves 73 cells and supplies 1.6 bits.

The third constraint is an observation by optical emission spectroscopy (OES). A spectrometer that has been calibrated with a standard lamp measures the absolute intensity of the radiation from excited argon atoms. A spectrometer does not measure a density. Two equations lead from the intensity to the quantities of the plasma.[258] The first one connects the intensity with the emitting atoms. An atom in the excited state $i$ decays to a lower state $j$ and emits a photon of the frequency $\nu_{ij}$. The intensity of this spectral line is

$$I_{ij} = \frac{h\nu_{ij}}{4\pi} A_{ij} \int n_i \, \mathrm{d}\ell. \tag{16}$$

Here $I_{ij}$ is the power per area and solid angle, $h$ the Planck constant, $A_{ij}$ the tabulated probability of the transition per unit time, and $n_i$ the density of the atoms in the state $i$. The integral runs along the line of sight. If the plasma is uniform over the length $\ell$ and does not absorb its own radiation, Eq. (16) gives the density of the emitting atoms, $n_i = 4\pi I_{ij}/(h\nu_{ij}A_{ij}\ell)$.

At low pressure an excited atom usually emits its photon before it collides with another particle. In the steady state, the electrons then excite as many atoms per second as decay by radiation:

$$n_g n_e K_i(T_e, x) = n_i \sum_k A_{ik} \tag{17a}$$

$$K_i = \int \sigma_i(E)\, v\, f(E)\, \mathrm{d}E. \tag{17b}$$

Here $\sigma_i$ is the cross section for the excitation of the state $i$ by an electron of the energy $E$ and the speed $v$. The sum runs over all lower states $k$ to which the atom can decay. This balance is known as the corona model.[258] It is the simplest version of the models of excited states in Sec. II B. Together, the two equations turn the intensity into a statement about the electrons:

$$n_e K_i(T_e, x) = \frac{4\pi I_{ij}}{h\nu_{ij} A_{ij} \ell} \frac{\sum_k A_{ik}}{n_g}. \tag{18}$$

Everything on the right-hand side is either measured or known, while the left-hand side is a product. One intensity therefore does not give $n_e$, $T_e$ and $x$ individually, but only one combination of them. Lines with other excitation energies add further combinations. The density of another species, for example of oxygen atoms, is obtained from the same two equations. A small, known amount of argon is added, and the oxygen line is compared with an argon line that is excited by the same electrons.[259] The unknown $n_e$ cancels in the ratio, and the density of the oxygen atoms follows from the density of the argon and the ratio of the two rate coefficients.[259,260] These coefficients again contain an assumption. When the method was tested against a direct measurement in an oxygen discharge, one calculated cross section for the argon line had to be multiplied by three to give the correct density, while another one gave reasonable results without a correction.[259] In our example we do not consider individual lines. The observation is the total emission intensity of argon, with one rate coefficient $K_{\mathrm{ex}}(T_e, x)$ for the sum of all excitations in place of $K_i$, and it is taken as $n_{\mathrm{e}} K_{\mathrm{ex}}(T_{\mathrm{e}}, x)$ times a known factor. Every excitation thus counts as the same amount of radiation.

OES leaves 9 of the 73 cells and supplies 3.0 bits. After this observation, 3.2 bits are left. The remaining states are not two separate ones as in the first example but form a continuous line [Fig. 7(b)]. Therefore, we can see that a hot plasma of low density emits the same intensity as a cooler plasma of more than twice the density, because the energy distribution changes along the line as well. This is a compensation as in Sec. II C. Therefore, to determine a unique system state, other information has to supply the last 3.2 bits. Figure 7(a) shows two possibilities to the right of the dashed line. In the first one, a Maxwellian distribution ($x = 1$) is assumed. Only one cell is thus left. Its state has an electron temperature of 2.4 eV and an electron density of $2.4 \times 10^{17}\ \mathrm{m}^{-3}$. This is not the true state, although it is unique, because the cell does not contain the real state defined above. In the second one, the Maxwellian distribution is not assumed, but instead the electron density is measured in addition to OES. Again, only one cell is left, but this cell contains the real state. The entropy of our knowledge is zero in both cases, but only the second one leads to the real state. A real measurement of the density has an error. With an error of ±10%, three cells or 1.6 bits would be left. The number of bits also depends on the resolution. With 64 to 4.19 million cells at the start, 2.0 to 6.1 bits are left after OES. The Maxwellian assumption, however, leads to a cell without the real state at each of these resolutions.

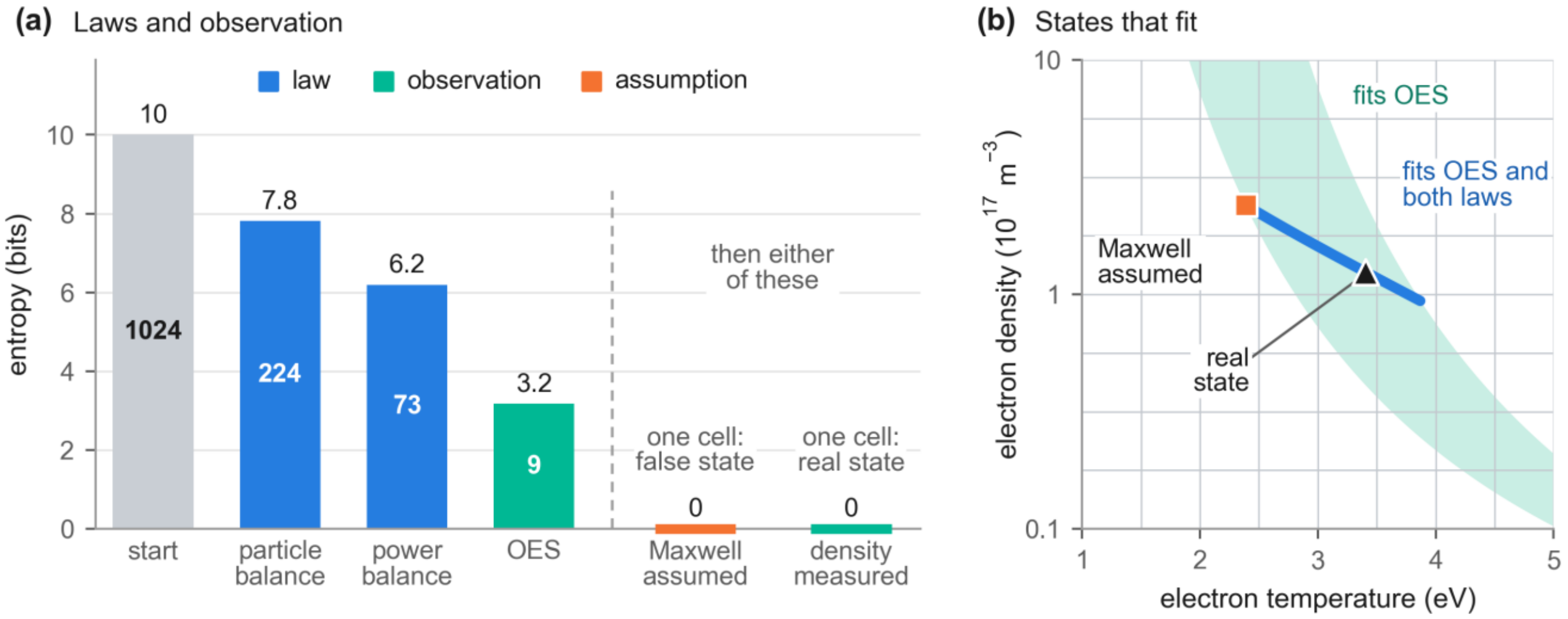

**FIG. 7.** Second example: a model of an argon discharge with synthetic data. (a) Entropy that is left after each constraint. The numbers inside the bars are the numbers of cells that are left. The color shows the kind of constraint that was added, and the decrease from one bar to the next is the information that it supplies. After OES, to the right of the dashed line, there are two alternatives: the assumption of a Maxwellian distribution, or an observation of the electron density. Each of them leaves one cell. With the assumption, this cell does not contain the real state (false state). With the observation, it does (real state). (b) States that give the same emission intensity (green area) and states that also satisfy both laws (blue line). The thin gray lines are the borders of the cells. From the upper left to the lower right of the line, the distribution changes from Maxwellian to Druyvesteyn. Square: state that follows from the Maxwellian distribution. Triangle: the state that was defined as the real one.

### *1. Studying the system using a PINN*

A PINN is given the two physics laws and the observation together. We use the same steady state as in Fig. 7, so that the networks can be compared with the count. In a steady state of a 0D model there is neither time nor position. The network therefore does not represent a field, and the laws in its loss are algebraic equations without derivatives. Its inputs are the two known numbers, the generator power and the emission intensity, which stay the same during the training. Its outputs are the four hidden quantities $T_e$, $n_e$, $\eta$ and $x$, each within the range of the list. This is the simplest form of a PINN. As in the PINNs of Sec. III, the laws and the observation act through the loss. The network has two hidden layers of 12 neurons with the hyperbolic tangent as the activation function. The loss is the sum of three squares with equal weights,

$$L = r_1^2 + r_2^2 + r_3^2 \tag{19}$$

where $r_1$ is the violation of Eq. (14), $r_2$ the violation of Eq. (15) and $r_3$ the misfit to the observed intensity. The violation of a law is the natural logarithm of the ratio of the gain (ionization or absorbed power) to all losses in the same equation. The misfit is the natural logarithm of the ratio of the calculated to the observed intensity. A published PINN for a chlorine discharge is based on a model of the same type.[261]

We trained 100 networks with 5000 steps of the Adam method. The learning rate, which sets the size of the steps, decreases from $10^{-2}$ to $10^{-4}$. The networks differ only in their random initialization. By the usual criteria, the training was successful for all of them. The loss decreases to zero within the rounding error of the computer (below $2 \times 10^{-28}$ for all of them) [Fig. 8(a)], so that every network satisfies both laws and reproduces the observed intensity. Nevertheless, the networks return different plasma states [Fig. 8(b)]. The electron temperature lies between 2.7 and 3.8 eV, the electron density between $1.0 \times 10^{17}$ and $2.0 \times 10^{17}$ $m^{-3}$, and $x$ between 1.1 and 1.9. All of these states lie on the blue line of Fig. 7(b), but only 31 of the 100 networks end in the cell of the real state. The loss does not distinguish these 31 networks from the others.

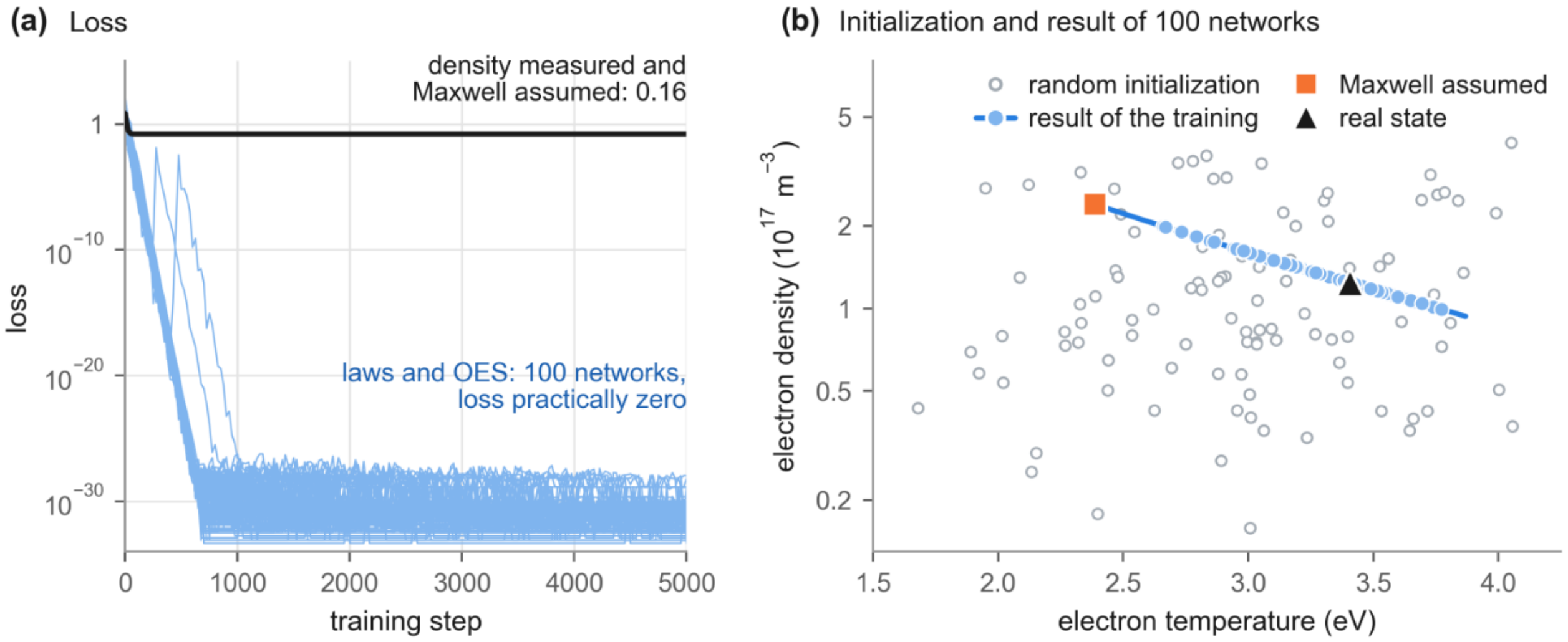

**FIG. 8.** One hundred PINNs for the steady state of Fig. 7, trained with the same laws and the same emission intensity from different random initializations. (a) Loss during the training. Blue: the 100 networks. Black: 100 further networks with the measured density in the loss and a Maxwellian distribution built in (average). (b) States of the 100 networks after the random initialization (open circles) and after the training (blue circles). The blue line is the same as in Fig. 7(b). Square: result of 100 further networks with a Maxwellian distribution built in. Triangle: the real state, which is also the result of 100 further networks with the measured density in the loss.

In this PINN example, we again have 3.2 bits, because the constraints are the same as in the count, leading to the uncertainty of the system state in our knowledge as shown in Fig. 8(b). Two balances and one intensity are three equations for four unknown quantities. The three equations are independent of each other, because the matrix of their derivatives with respect to the four quantities has rank 3. One combination of the four quantities remains undetermined, and along the blue line all three parts of the loss are zero, whatever weight each part is given. The training does not supply the missing information. It moves each network from its random initialization to a state on the line and stops there. The algorithm thus chooses one of the remaining states, as described in Sec. III A, but our knowledge of the plasma has not increased, and 3.2 bits are still missing. The distribution of the results does not show how many bits are missing. Two thirds of the networks end in only two of the nine cells. The size of the network and the settings of the training also influence this distribution. With 50 instead of 12 neurons in each layer, the loss decreases to zero again, but 99 of 100 networks end in one and the same cell, with temperatures near 3.9 eV, and none ends in the cell of the real state. With a ten times smaller learning rate, the results of these larger networks are again distributed along the line. If the networks chose each of the nine cells with equal probability, the entropy of their answers would be 3.2 bits. At the original learning rate, it is 2.3 bits with 12 neurons and 0.1 bits with 50, although the same nine cells are left in both cases. Repeated training runs can thus agree with each other although their result is not the real state.

The same calculation shows how the missing information is usually replaced by an assumption that remains unnoticed. In many models the rate coefficients are calculated for a Maxwellian distribution before the training. We repeated the training in this way, with $x = 1$. All 100 networks now return the same state. The loss is as small as before, no bits are left, and the result is the false state of Fig. 7(a). If the measured density is used as a second observation instead, the loss contains a fourth square, $r_4^2$, where $r_4$ is the natural logarithm of the ratio of the calculated to the measured density. All 100 networks then return the real state. If the Maxwellian distribution is assumed as well, no state satisfies all constraints. The loss then stays at 0.16, and the false assumption is revealed.

### *2. Approaches to obtaining a unique state*

Table III summarizes the results. In this example, a unique state can be obtained by three approaches. The first one is the choice that the algorithm makes, as in the PINN. This choice supplies none of the 3.2 bits. The second one is an assumption. The Maxwellian distribution leads to almost twice the real density. The third one is an observation of another kind. The density can be measured, for example, with microwaves. A further law could supply bits as well. In a real discharge, the heating and the collisions of the electrons determine the shape of their energy distribution, which our model treats as free. The equation for this, the Boltzmann equation, could supply a part of the missing 3.2 bits.

**TABLE III.** States left in the count and states returned by the PINNs in the argon example.

| In addition to both laws | Count | 100 networks (PINNs) |
| --- | --- | --- |
| OES | 9 cells, 3.2 bits; $T_e$ = 2.4 to 3.9 eV | $T_e$ = 2.7 to 3.8 eV, in 8 of the 9 cells |
| OES, Maxwellian distribution assumed | 1 cell, 0 bits; false state with $T_e$ = 2.4 eV | All return the false state |
| OES and density | 1 cell, 0 bits; contains the real state with $T_e$ = 3.4 eV | All return the real state |
| OES and density, Maxwellian distribution assumed | No cell is left | No state fits; the loss stays at 0.16 |

Through this plasma example, we can add two conclusions to the first example. First, we verified the idea that an entropy of zero means that our knowledge allows only one state, but this state can be false, as the Maxwellian distribution has shown. Bits therefore have to be reported together with their source. Second, a law can contain a hidden assumption. The particle balance is a conservation law, but the ionization rate in it depends on the energy distribution. If a Maxwellian is built into the rate coefficient from the beginning, only 32 cells are left, and the particle balance seems to supply 5.0 bits. Counted one after the other, the law supplies only 2.2 of them and the assumption 2.8 (not 3.2 as above, because a share depends on the order). This becomes visible only if the assumption is listed separately and varied. The same holds for the cross sections, the wall losses, the gas temperature and the model of the emission, which we have kept fixed here.

The example is an illustration and not a validation against an experiment. The same model has produced the observations and is used in the count, so that errors of the model itself are not revealed. It neglects, for example, that a spectrometer measures many individual lines, which contain more information than their sum, that atoms in long-lived (metastable) states do not radiate and can be ionized by slow electrons, that excited states are also populated from higher ones (cascades), and that the discharge heats the gas. The model is not new, and the effect of the energy distribution on temperature and density is known.[251]

## D. Relation of CREA to existing theories

Information theory asks how uncertain our knowledge of a state is. Bayesian experimental design asks which measurement is most useful. Identifiability theory asks whether the answer is unique. CREA asks which laws, observations or assumptions supplied the bits that make the answer unique and how we should design our experiment or physics-informed machine learning so that laws and observations alone leave a unique state. Table IV compares the theories, with the argon discharge as the common example.

Information theory provides the entropy, the bit and the sum of Eq. (12). Averaged over all possible observations, this sum is known as the chain rule.[14,15] The information in a single observation can be defined in several ways that give the same average.[262] Of these, only the decrease in entropy accumulates from one step to the next.[262] For a declared list of states, the principle of maximum entropy provides the probabilities that follow from given constraints and from nothing else.[263] Counting the states that a physical rule allows is also not novel. In 1935 the arrangements of the hydrogen atoms in ice were counted in this way.[264] In our units, the rule that two of them are close to each oxygen atom supplies 1.4 of 2 bits per molecule, and the 0.6 bits that are left agree with the measured residual entropy.[265] Information theory also shows that no processing of an observation can add information about the state.[15] The choice that an algorithm makes beyond the observation is therefore not information about the system state. The theory does not ask, however, whether a bit rests on evidence or on an assumption.

**TABLE IV.** Comparison of constraint-resolved entropy analysis (CREA) with existing theories.

| Theory | Question | Role of the laws | Role of the algorithm | Answer in argon example |
| --- | --- | --- | --- | --- |
| Information theory, maximum entropy | How uncertain is our knowledge of the state? | Given constraints | Cannot add information to the observation | 3.2 bits are left after OES |
| Bayesian inference and experimental design | How probable is each state? Which measurement is most useful? | Usually part of a fixed model | Not listed | An exact density measurement would supply all of the last 3.2 bits |
| Identifiability theory | Do equations and observation determine the state? | Taken as given and exact | Excluded on purpose | No after OES. Yes with the density, and also with the false assumption |
| Machine learning | How well does a model work on new data? | Prior knowledge | Subject of the theory | No statement about an individual state |
| CREA (this article) | Which source supplied the bits that make this state unique? | Entries, one by one | Chooses among the remaining states, supplies no bits | Laws 3.8, OES 3.0; then density 3.2, or assumption 3.2, or 3.2 still missing, and the algorithm chooses |

In a Bayesian calculation, a physics law can be treated like a measurement with the result “the equation is satisfied.” This has been done in inverse theory,[266] in numerical analysis,[267] for the force balance of tokamak plasmas[268] and for neural networks.[269] If such a calculation uses the same candidates and the entropy as the measure, it gives the same bits as our count. However, experimental design usually takes the laws as part of a fixed model and asks which measurement is most useful.[270–272] It has selected measurements from a published data set on the plume of a Hall thruster.[273] For real measurements on a heated tube that can produce sound by itself, the gain has been stated in bits.[274] After the other parameters of the tube had been fixed in earlier experiments, the three best of 120 operating points were enough to bring the uncertainty of the model below that of the measurements.[274] The information supplied by the laws is not stated. In the result of a Bayesian calculation, the laws, the assumptions and the prior are merged. Model comparison can weigh one assumption against another,[10] but it does not state how many bits each of them has supplied. These contributions could be distinguished by repeating the calculation with the laws and the assumptions added one by one. CREA requires exactly this stepwise calculation as a standard part of the report.

Identifiability theory asks whether the observation determines the parameters or the states if the equations are given.[11,13,275] The answer is yes or no, the number of solutions,[276] or an interval for each parameter.[12,277] The theory gives proofs and needs no list of candidates, which is a clear advantage over a count. It has also shown that a conservation law with a known total can make an insufficient measurement sufficient.[278] However, the laws are taken as given and are not counted as a source of information. The algorithm is excluded on purpose.[279] In the argon example, a test with small changes around the real state finds that the laws and OES do not determine one combination of the four quantities. With the measured density the state becomes identifiable, but also with the Maxwellian assumption. Identifiability theory does not distinguish these two answers, although only the first is based on evidence. There are also other research fields that have developed related theories. In models of metabolism, the entropy of the set of reaction rates that satisfy the balance of mass and the limits of the reactions has been computed.[280] In hydrology, a way has been shown to measure the information that a model supplies and the information that it has stored from hypotheses and observations.[281] When satellite data were combined with a land model, the information from the model, the information added by the data and the part lost by the algorithm were measured on one entropy scale.[282] The loss was traced to individual assumptions of the algorithm.[282] These numbers are averages over many places and times, they need independent measurements for comparison,[282] and the laws in the model are not counted one by one. In another study of hydrology, the uncertainty has been followed from the conservation laws through the model assumptions to the calibration.[283] This work shares with ours the idea of going step by step and of asking what each step adds, and it shows that the certainty of a single calibrated solution is only apparent.[283] However, its measure is the width of the uncertainty band of the predicted river flow,[283] while we count the possible states of one system in bits. Its conservation laws are the starting point[283] and are not quantified, while we count each law separately. In addition, its calibration is one step that adds information,[283] while we distinguish the observation, which supplies bits, from the choice that the algorithm makes, which supplies none.

In machine learning, the benefit of individual equations and boundary conditions has been measured by how much they decrease the prediction error, averaged over their combinations.[284] This benefit depends on the other equations and on the amount of data,[284] just as the share of a law in our first example depends on the other constraints. It becomes negative for a wrong equation, but with many data this can also happen for a correct one.[284] The question is different, however. This measure shows how much a law improves the predictions of a network on average, and it needs a known solution for comparison. CREA shows how many possible states of one system a law excludes. It needs no known solution, but it needs a declared list of candidates, and it does not recognize a wrong constraint as long as at least one state is left. The benefit of a physics law can also be compared with that of an observation. In a simulated supersonic flow, a pressure sensor near the critical corner reduced the error of the reconstructed streamwise velocity from 1.15% to 0.61%, while the same sensor farther away gave no improvement.[285] An additional law, the absence of rotation in the flow, reduced the error to 0.48% without the pressure sensor.[285] The benefit of the same sensor thus depended on its position, and a law could replace it. The number of independent ways in which a network can still change its answer without violating a differential equation has been counted.[286] For an ordinary differential equation, it is the number of integration constants.[286] The preference of network architectures has been estimated in bits.[287,288] This last number belongs to learning theory. It states how many bits an algorithm needs to be correct on new data.[287,288] The rest in Eq. (12) states how many bits are still missing when an algorithm chooses one of the remaining states. This number does not depend on the quality of the algorithm.

CREA therefore makes two contributions. The first one is that it quantifies the information that each source brings to a reconstructed state. Every physics law, every observation and every assumption is assigned its own number of bits, on the same scale. The order in which the physics laws, the observations and the assumptions are added determines how many bits each of them provides, so that this order has to be reported together with the bits (Sec. IV A). An assumption is counted separately, also when it is hidden inside a law or an observation, and the choice that the algorithm makes should not be considered as knowledge about the system. Neither a count step by step nor the sorting of an entropy by source is new, as the works above show. What is new is that both are done together, for each constraint and for one reconstructed state. The second contribution is the balance equation of physical information, Eq. (12), which we developed from the Shannon entropy. It sorts the known sum of information theory by source, with every law as an entry of its own and with a “rest” term for the bits that are still missing. Like a balance of mass or energy, it compares two sides: the entropy at the start, which is the information that is needed, and the information that the physics laws, the observations and the assumptions supply. A balance of mass or energy that does not close reveals an error. If the two sides do not balance here because less is supplied than is needed, this does not reveal an error but the uncertainty of the researcher about the system. It is a warning that our knowledge does not yet determine the state, and the rest $H_{\text{rest}}$, which closes Eq. (12), states how many bits are missing. Even if nothing is missing, the determined state is not necessarily the real one. The balance should be evaluated for each reconstructed state, before this state is reported as the only one that the evidence allows.

This article proposes CREA and the balance equation of physical information for the first time, but it is merely a proposal of such an approach. Our future papers will treat them rigorously, with a strict and formal mathematical derivation and proof. In this paper, we focus on raising the question and summarizing recent published works.

## V. CONCLUSIONS

The main purpose of this article is to raise the question in its title: Can physics-informed machine learning and experimental observations give you a unique system state? An experiment observes only a part of the state. If different hidden parts agree with the same observation, a reconstructed state is only one of several possible ones, however well it fits the data.

The studies that we have reviewed show that this question is indeed an issue. There are five reasons why the observation of an experiment does not determine a unique state, and we found each of them in plasmas and most of them also in fluid dynamics or solid-state materials science. A signal is the sum of many contributions, it becomes a quantity only through a model, different causes compensate each other, a variable that matters is not observed, or a hidden variable carries the past of the system (Fig. 3). Where the possible states could be distinguished, this was mostly achieved by an observation of another kind or under other conditions, and not by a more precise repetition. Simulation does not remove this problem, because its variables are those of the model. Machine learning inherits this problem through its training data and makes it less visible, because an algorithm usually returns a unique state whether or not the evidence allows others (Sec. III A). Physical constraints in the training exclude only states that violate them, and several states can satisfy them. A wrong label or a wrong physical model can even lead to a unique state that fits well but is not real. A small loss, the agreement of repeated training runs and good predictions do not prove that the returned state is the real one (Sec. III B).

To address this problem, we propose, for the first time, constraint-resolved entropy analysis (CREA). The strict mathematical derivation and proof of this theory will be given in future papers. CREA quantifies the information that physics laws, observations and assumptions bring to a reconstructed state, and it connects these contributions in the balance equation of physical information, Eq. (12). In this equation, they are compared with the Shannon entropy of our knowledge at the start, which is the number of bits that are needed. If they supply fewer bits than are needed, the two sides do not balance without the rest $H_{\mathrm{rest}}$, and this is a warning that our knowledge does not yet determine the state. The real system is always in one unique state, and the aim is to find this true state. When the Shannon entropy of our knowledge has decreased to zero at the declared resolution, a unique state is left, which is not necessarily the real one. An assumption can lead to a unique state without evidence. An algorithm can also return a unique state, but it has then only chosen one of the possible states, and the missing bits are not supplied.

In our first example, a body on a straight line, Newton’s law and four observations supplied all of the 9 bits. Another correct law, the work-energy theorem, supplied nothing, because it follows from the others. In the second example, the model of an argon discharge tested with synthetic data, two laws and the total emission intensity left 3.2 of 10 bits. One hundred physics-informed neural networks (PINNs) chose among the states that were left and returned different plasma states. The assumption of a Maxwellian energy distribution left 0 bits and a false state. An observation of the density left 0 bits as well, but it kept the real state. The loss was small in all three cases. Only the balance shows whether evidence has supplied the last bits.

Therefore, we can propose the completeness of experiments and of physics-informed machine learning combined with experiments. An experiment or a machine learning method is complete if laws and observations alone leave a unique state, for a declared target and at a declared resolution. If several states are left, it is incomplete, and the number of missing bits quantifies the incompleteness. Completeness does not mean that the unique state that is left is the real one. The usual criteria, such as accuracy, repeatability, loss and test error, do not test for completeness. Identifiability theory asks a similar question but takes the equations as given (Sec. IV D). Related criteria have been proposed in nuclear physics, where a set of measurements is called complete if it leaves only one solution,[289] in control theory, where a state counts as observable if its entropy after the observation is zero,[290] and also in machine learning.[291] We are not aware of any work that gives every law, every observation and every assumption its own number of bits for one reconstructed state and shows how many possible states are left for the algorithm to choose from.

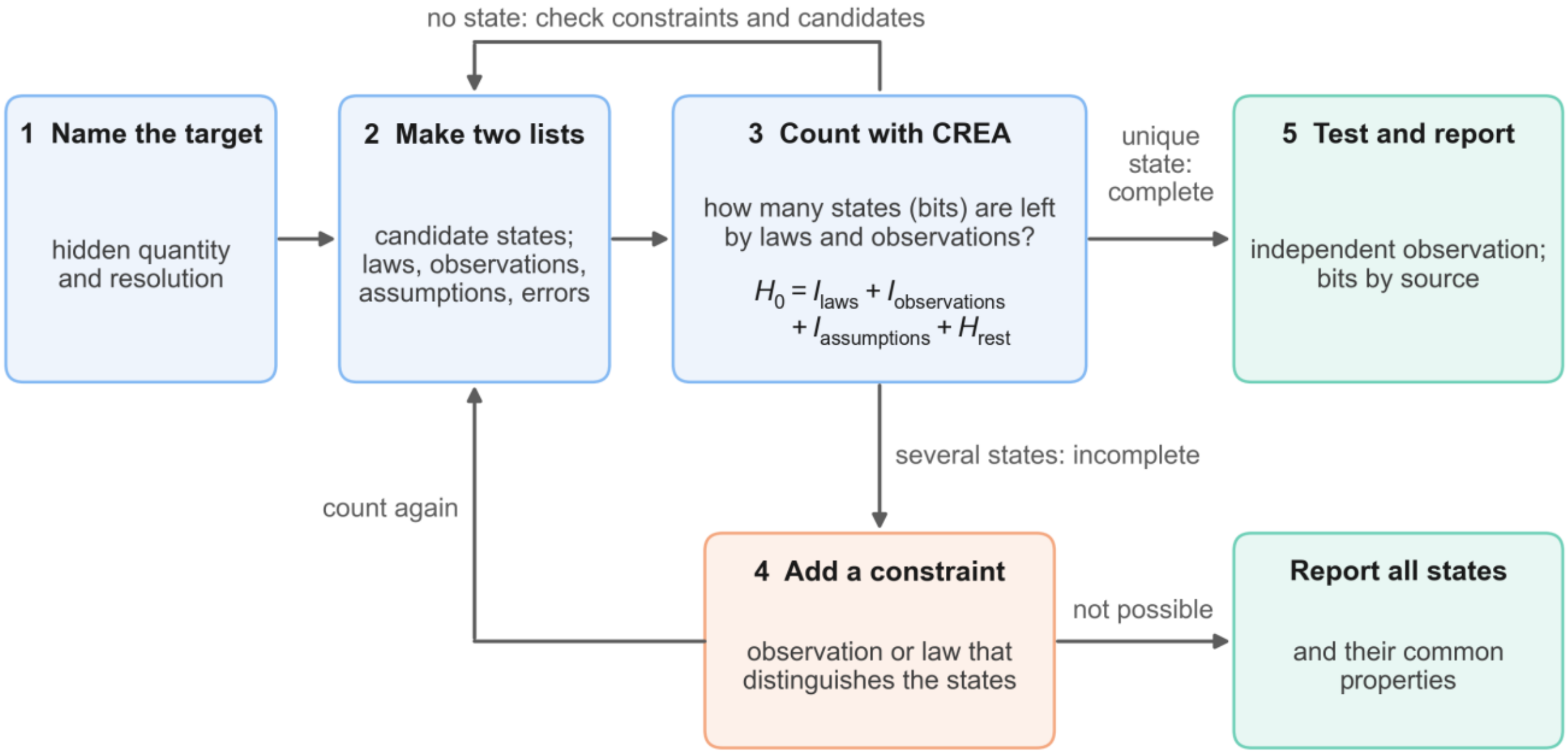

**FIG. 9.** Proposed steps that show whether a study is complete, and further steps if it is not. The count with constraint-resolved entropy analysis (CREA) and the balance equation of physical information, Eq. (12), can end with no state, a unique state or several states.

Figure 9 summarizes how a study can be tested for completeness. The first step is to name the target and its resolution, for example the OH density at the liquid surface, with a ratio of two between neighboring cells. The second step is to make two lists: the possible states (the candidates) and the constraints with their errors, separated into laws, observations and assumptions. The third step is to count, with CREA, the states that the laws and the observations leave, and to enter the bits of each source in the balance equation of physical information, Eq. (12). In this count, the other hidden variables are varied as well, because the target depends on them, but states that agree on the target count as one. Before an experiment, the count is made for every result that can be expected, and the design is complete only if each of them leaves a unique state. If no state is left, a constraint or its error is wrong, or the real state is missing from the candidates, for example because a hidden variable was overlooked. Both lists then have to be checked. If several states are left, the fourth step is to add an observation[270,292] or a law that distinguishes these states, and to count again. If this is not possible, all remaining states are reported, together with their common properties.[291] If a unique state is left, the last step is to test it with an independent observation, because a wrong constraint excludes states as efficiently as a correct one, and to report the bits of each source.

For models with a few unknown quantities, such a test is possible today (Sec. IV C). For real systems, three tasks remain. The first one is to handle the large number of states. A real discharge has far more than the 1024 states of our example, so that approximate methods are needed,[271,272] and the entropy cannot be estimated reliably if the cells far outnumber the samples.[293] The second one is to agree on common rules for the list of candidates and the width of the cells, so that two laboratories that study the same discharge arrive at the same number of bits. With real errors, constraints make states less probable instead of excluding them, and a single observation can even increase the entropy although it improves the result, which has been called a shortcoming of entropy as a measure.[294] The rules therefore have to define a small entropy below which the state is regarded as unique. They also have to specify which part of a constraint counts as evidence.

Observations and laws can contain assumptions (Secs. II B and IV C), and the error of a model can hardly be distinguished from the effect of the coefficients that are fitted with it.[84,295] The third one is to develop a general formulation of the theory, including a strict decomposition of the information, which this review does not derive. The test does not need this decomposition, but it would give each source a share that does not depend on the order of the count. An average over all orders does this too, but it hides how much two sources have in common,[296] and for three or more sources, commonly required properties of a decomposition contradict each other.[297]

Overall, the question we raised in this article should concern everyone who reconstructs hidden variables in a plasma, in a flow or in a solid, especially those who are using machine learning methods. We therefore call for completeness to be tested before an experiment is built or a network is trained, and to be reported with every reconstructed state. Without this test, we cannot say whether the evidence has determined a unique state or whether we have only chosen one.